\documentclass{aa}
\usepackage{graphicx}
\usepackage{txfonts}
\usepackage{placeins}
\usepackage{natbib}
\usepackage[colorlinks,allcolors=blue,bookmarks=false]{hyperref}
\usepackage{xcolor}
\usepackage{amsmath}
\newcommand{\mH}{m_{\rm H}}
\newcommand{\muH}{\mu_{\rm H_2}}
\newcommand{{\um}}{\,$\mu$m}
\newcommand{\Teff}{T_{\rm F}}
\newcommand{\Dimc}{\mathcal{D}_{\rm C}}
\newcommand{\Dim}{\mathcal{D}}
\newcommand{\Timc}{\mathcal{T}_{\rm C}}
\newcommand{\Tim}{\mathcal{T}}

\begin{document}

\title{Correcting underestimated surface densities of molecular clouds
       derived from \emph{Herschel} images by single-temperature fitting\thanks{The tables of the correction factor, the
       field factor, and the constants of the temperature relation are available in electronic form at the CDS via anonymous
       ftp to \url{cdsarc.cds.unistra.fr} (130.79.128.5) or via \url{https://cdsarc.cds.unistra.fr/cgi-bin/qcat?J/A+A/}.}}

\author{Alexander Men'shchikov\inst{1}}
\institute{D\'epartement d'Astrophysique (DAp), IRFU, CEA Saclay, Universit\'e Paris-Saclay, 91191 Gif-sur-Yvette, France\\
\email{alexander.menshchikov@cea.fr}}

\date{Received / Accepted}
\offprints{Alexander Men'shchikov}
\titlerunning{Correcting surface densities derived from single-temperature fitting}

\abstract{Surface densities $\Sigma$ of molecular clouds are derived by fitting one modified blackbody to each pixel of
far-infrared images. In dense structures, the fitted temperature is dominated by the warmer material along the line of sight, and
$\Sigma$ is underestimated by more than a factor of $2$ in the densest material. The spectral shapes reveal this underestimation,
but too weakly to correct it. This paper presents a correction method calibrated on radiative transfer models. A single relation
between the dust temperature and the effective column that shields the dust from the interstellar radiation field reproduces the
temperatures of $2086$ models of embedded Bonnor--Ebert spheres and $7$ cylindrical filaments with a scatter of $2.4$\%. The
correction factor is an explicit function of the derived $\Sigma$, depends only slightly on the shapes of structures, and is
adapted to radiation field strengths $G_0 = 0.98$--$483$. The method applies to any $\Sigma$ image derived by single-temperature
fitting, at any angular resolution, and also gives corrected dust temperatures. Applied within the \emph{hires} method, it largely
removes the broadening of structures caused by the single-temperature fits at coarser resolutions. Tests on $1815$ additional
models of cores, the filaments, and a simulated star-forming region show that the correction raises the median core mass from
$0.61$ to $0.96$, the filament linear densities from $0.60$--$0.96$ to $0.93$--$1.01$, and the total $\Sigma$ of the region from
$0.66$ to $0.92$ of the truth. Core masses can thus be measured in corrected images, instead of fitting their integrated fluxes. In
a dense area of the \object{Aquila} cloud, the correction raises the total $\Sigma$ by a factor of $1.89$. For the adopted dust
properties and known field strengths, the errors relative to the models are ${\sim}20$\% in diffuse material and ${\sim}25$\% in
dense structures. For real clouds, the uncertainties are ${\sim}30$\% and ${\sim}50$\%.}


\maketitle
\nolinenumbers


\section{Introduction}
\label{sec:intro}

Far-infrared and submillimeter imaging surveys of nearby and distant molecular clouds with the \emph{Herschel} Space Observatory
\citep{Pilbratt_etal2010} have greatly advanced the understanding of the structure of star-forming regions
\citep[e.g.,][]{Andre+2010, Motte+2010, Andre+2014}. One of the most important quantities is the surface density $\Sigma$ of dusty
gas, derived by fitting an optically thin modified blackbody to the intensities $I_{\!\lambda}$ of each pixel
\citep{Hildebrand1983}. The fitting gives one temperature $T$ and one surface density $\Sigma$ for the line of sight of each pixel.

Dense cores and filaments are extracted from the surface density images, and their masses, linear densities, widths, and other
properties depend on the accuracy of the images. Fitting the intensities of the \emph{Herschel} wavebands at a common resolution
gives surface density images with the poor angular resolution of $36.3{\arcsec}$ of the $500${\um} waveband. A multi-resolution
differential scheme \citep{Palmeirim+2013} can enhance the resolution to $18.2{\arcsec}$. The \emph{hires} method
\citep{Menshchikov2021method}, also based on fitting pixel intensities, produces sharper surface density images at the resolutions
of all observed wavebands, in practice usually at $13.5{\arcsec}$ of the $160${\um} waveband.

The fitting procedure assumes a constant temperature along the line of sight. This is a reasonable approximation for diffuse
material, whose temperatures vary little with depth, but it fails for a cold dense structure embedded in a warmer cloud. The
derived temperature is weighted by the emission, hence by the warmer material, which leads to underestimated surface densities. The
size of the effect on surface density follows from the wavelength-dependent sensitivity of the Planck function to the temperature,
\begin{equation} 
  \frac{\partial \ln \Sigma}{\partial \ln T} =
-\,\frac{x_\lambda}{1-{\exp\left(-x_\lambda\right)}}, \quad x_\lambda \equiv \frac{h_{\rm P} c}{\lambda k_{\rm B} T},
\label{eq:sensitivity}
\end{equation}
where $\lambda$ is the wavelength, $c$ is the speed of light, $h_{\rm P}$ is the Planck constant, and $k_{\rm B}$ is the Boltzmann
constant. At $T = 10$\,K, this derivative equals $-9.0$, $-5.8$, $-4.2$, and $-3.0$ at $\lambda$ of $160$, $250$, $350$, and
$500${\um}, respectively. If the temperature of a cold core is overestimated by only $1$\,K, the surface density derived at
$500${\um} is underestimated by $24$\% and the one derived at $160${\um} is underestimated by a factor of $2.3$.

This systematic underestimation, called the bias below, cannot be corrected by a constant factor: it grows with the surface density
of the surrounding cloud, because denser clouds produce larger temperature contrasts along the line of sight, that is, larger
ratios of the temperatures of the warmest and the coldest dust on it. The bias is also expected to grow with the concentration of a
structure, because the central parts of a more concentrated structure are better shielded.

The bias has been studied with radiative transfer models of clouds, cores, and filaments \citep{Shetty+2009b, Malinen+2011,
Juvela+Ysard2012, Juvela+2013}, which found that the fitting underestimates the surface density toward the densest structures by up
to a factor of $3$ \citep{Juvela+2013} and the masses of cores derived from their integrated fluxes \citep{Menshchikov2016}. The
proposed remedies invert the intensity profiles of a core assumed to be spherical \citep{Roy+2014}, distribute the surface density
along each line of sight over several temperatures fitted to all wavebands at their own resolutions \citep{Marsh+2015}, or fit
radiative transfer or empirical models to the images of a whole cloud \citep{Juvela+2013, Juvela+Montillaud2013}. They need an
assumed geometry, a model of the cloud, or a multi-temperature fit, whose accuracy is limited by that of the photometry
(Appendix~\ref{app:colors}). The method developed in this paper needs none of them: calibrated on radiative transfer models, it
multiplies any surface density image by a factor that depends on the value of each pixel and on the radiation field.

Sections~\ref{sec:models}--\ref{sec:corr} describe the models, the relation between the dust temperature and the attenuating
column, and the correction factor derived from it. Sections~\ref{sec:valid} and \ref{sec:aquila} test the correction and apply it
to the \object{Aquila} cloud. Appendices~\ref{app:rtmodels}--\ref{sec:limits} give details.

In this paper, images are denoted by calligraphic letters, e.g., $\Dim$ for a surface density image and $\mathcal{F}$ for an image
of correction factors. The surface density along the line of sight of a pixel is denoted $\Sigma$, and $O$ denotes the angular
resolution of an image, the full width at half maximum of its beam. A numeric subscript indicates the resolution (e.g.,
$\Dim_{13.5}$ at $O = 13.5{\arcsec}$).


\section{Radiative transfer models}
\label{sec:models}

The surface density correction method is based on accurate radiative transfer models of spherical cores, cylindrical filaments, and
a diffuse cloud, in which the true surface density is known. All models were computed with the Monte Carlo dust continuum
radiative transfer code \emph{radmc-3d}\footnote{\url{https://www.ita.uni-heidelberg.de/~dullemond/software/radmc-3d}}
\citep{Dullemond+2012} to derive their one-, two-, or three-dimensional temperature structure and images of their surface density
and emergent surface brightness in the \emph{Herschel} photometric bands.

The models were heated from outside by the isotropic interstellar radiation field \citep{Black1994}, which has the strength $G_0 =
0.98$ in the units of \citet{Habing1968}. A hot blackbody component of $2.2{\times}10^4$\,K was added to obtain stronger fields.
Integrated over its far-ultraviolet part, the adopted fiducial field has $G_0 = 10$. The dust opacity (per gram of dust) was based
on that tabulated by \citet{Ossenkopf+Henning1994} for grains with thin ice mantles, corresponding to a coagulation time of
$10^{5}$\,yr and a hydrogen atom number density of $10^{6}$\,cm$^{-3}$. The tabulated values at $\lambda \ge 60${\um}, with a slope
of about $-1.8$, were replaced with a similar power law $\kappa_\lambda \propto \lambda^{-2}$, and the opacities at $0.1$--$1${\um}
were extrapolated as $\kappa_\lambda \propto \lambda^{-0.87}$, as in \citet{Menshchikov2016}. All opacities were multiplied by a
factor of $1.0746$, so that at $\lambda \ge 60${\um} they agree within $0.5$\% with $\kappa_\lambda = 10\,(300\,\mu{\rm
m}/\lambda)^2\,{\rm cm^2\,g^{-1}}$, commonly used in observational studies and adopted in all other calculations of this paper.
Isotropic scattering was assumed. The models were placed at a distance of $260$\,pc, adopted for the \object{Aquila} cloud
\citep{Konyves+2015}.

\subsection{Cores}
\label{sec:modcores}

Each model of a core was a Bonnor--Ebert sphere \citep{Ebert1955, Bonnor1956}, with the radial volume density distribution
$\rho(r)$ of an isothermal sphere, embedded in a uniform spherical envelope that represented the surrounding cloud. Three grids of
models were computed (Appendix~\ref{sec:grid}). The $2086$ models of the main grid spanned surface densities
$3.75{\times}10^{20}$–$9.6{\times}10^{22}$\,cm$^{-2}$ of the envelope, core masses $0.0016$–$31\,M_{\odot}$, and half-maximum
widths $0.003$–$0.25$\,pc of the surface density profile, with center-to-edge density ratios $1.04$--$2.1{\times}10^{3}$. The main
grid was used to fit the relation of Sect.~\ref{sec:relation}, together with the filaments. The $1815$ models of a subdivision
grid, with parameters between those of the main grid, served to test the correction (Sect.~\ref{sec:valgrid}). A grid of radiation
fields repeated $339$ models, mostly of the main grid, in $9$ fields with $G_0 = 0.98$--$483$ (Sect.~\ref{sec:g0corr}).

\subsection{Filaments}
\label{sec:modfil}

Each filament was computed twice, for two purposes. As an isolated cylinder, without any surrounding cloud, it was used to
determine the temperature relation (Sect.~\ref{sec:relation}). Inside a cylindrical envelope that represented the surrounding
cloud, which shields the outer parts of the filament and makes them colder, it was used to populate the simulated star-forming
region (Sect.~\ref{sec:modcloud} and Appendix~\ref{app:embfil}). The isolated cylinder had a length of $7.2$\,pc and the radial
volume density profile
\begin{equation}
  \rho(r) = \rho_{\rm C}\left(1 + \left(2^{2/\beta}-1\right)\left(2r/h\right)^{2}\right)^{-\beta/2},
\label{eq:fdens}
\end{equation}
truncated at the radius $R = 0.5$\,pc, where $h$ is the half-maximum width of the volume density profile and the factor
$(2^{2/\beta}-1)$ makes $h$ independent of the slope $\beta$ \citep{Menshchikov2021method}. The surface density profile of the
cylinder has the half-maximum width $H$ of $1.7$--$2$ times $h$ for the slope values $\beta = 2$ and $1.75$ and the extents $R/h \approx
9$--$20$ \citep{Menshchikov+Zhang2026}. Only the middle section of each cylinder was used, where the radiation entering through its
ends is negligible and the temperature depends only on the distance $r$ from the axis. Table~\ref{tab:cylpar} gives the model
parameters. The densest filament had an optical depth of $0.84$ at $100${\um} through its axis, too high for optically thin
emission, and was not used.

\begin{figure*}
\centering
\includegraphics[width=0.8\linewidth]{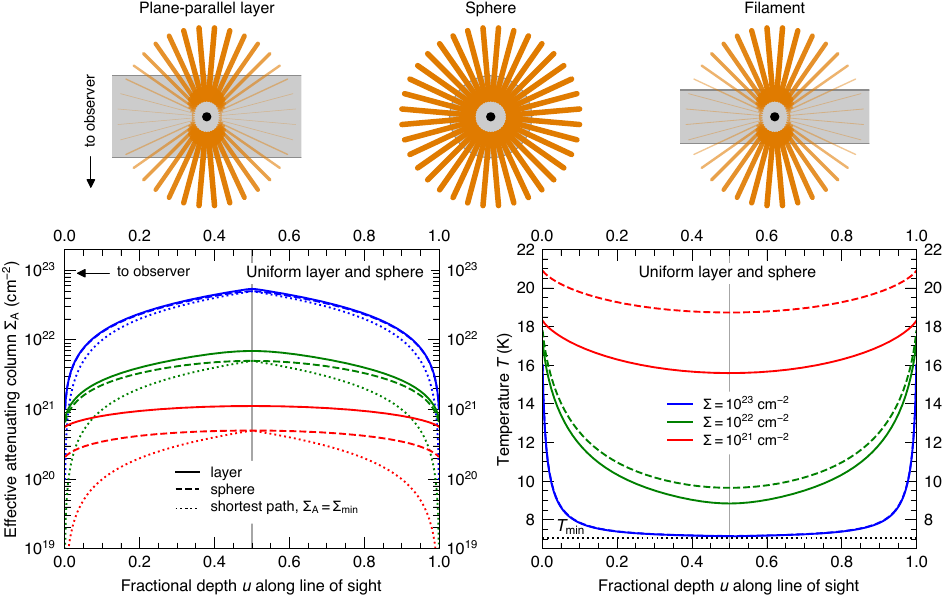}
\caption{Geometry of the dust attenuation in different structures. \emph{Upper}: The radiation that heats a dust grain (black point)
arrives from every direction after crossing very different columns. The rays are thicker where less material has been crossed. Most
energy arrives along the normal in the midplane of a layer, and no direction is favored at the center of a sphere. A cylindrical
filament resembles a layer along its axis and a sphere across the axis. \emph{Lower left}: The effective attenuating column
$\Sigma_{\rm A}$ of Eq.~(\ref{eq:seff}) against the fractional depth $u$ along the line of sight normal to a uniform layer (solid
curves) and along the diameter of a uniform sphere (dashed curves), for $\Sigma = 10^{21}$, $10^{22}$, and $10^{23}$\,cm$^{-2}$. The
dotted curves show the column $\Sigma_{\rm min} = \min\,(u, 1-u)\,\Sigma$ along the shortest path to the surface. The thin vertical
line marks the midplane of the layer and the center of the sphere. \emph{Lower right}: The dust temperature that follows from
$\Sigma_{\rm A}$ through Eq.~(\ref{eq:law}). The dotted line marks the floor temperature $T_{\rm min}$.}
\label{fig:geometry}
\end{figure*}

\subsection{Diffuse cloud and simulated star-forming region}
\label{sec:modcloud}

Most of the observed area of a molecular cloud is covered by extended diffuse material, referred to here as the diffuse cloud, or
simply the cloud. It was modeled as a rectangular box of $6.8{\times}6.8$\,pc with a $2$\,pc depth along the line of sight. Its
projection was a surface density map with scale-free fluctuations and with an enhancement toward the center
(Fig.~\ref{fig:cube3d}). The map was derived from the same scale-free background used previously
\citep{Menshchikov_etal2012,Menshchikov2021method,Menshchikov2021bench}. The volume density was constructed to fluctuate along
every line of sight with the same power spectrum as across the sky (Appendix~\ref{app:simcloud}). The surface densities of the
cloud were $3{\times}10^{20}$--$3{\times}10^{22}$\,cm$^{-2}$ (median $5{\times}10^{21}$\,cm$^{-2}$). The simulated star-forming
region combined this cloud with $7$ filaments and $96$ cores in an image of $1793{\times}1793$ pixels of $3{\arcsec}$. Every
structural component was computed with the radiative transfer code, so that its emission and its surface density were consistent.
The filaments and the cores were the models embedded in cylindrical and spherical envelopes (Sects.~\ref{sec:modfil} and
\ref{sec:modcores}), with the emission of their envelopes subtracted. The cloud material within the volumes of the filaments was
removed, so that the filaments were embedded in the cloud rather than superposed on it. The envelopes were matched to the simulated
cloud at the positions of the structures, so that the filaments and the cores were shielded approximately as at the middle depth of
the cloud (Appendices~\ref{app:embfil} and \ref{sec:grid}).

The emission of the simulated star-forming region was convolved to the \emph{Herschel} resolutions at $160$--$500${\um},
and its surface density $\Dim_{13.5}$ was derived with the improved \emph{hires} (Sect.~\ref{sec:apply}), in the same way as from
observed images. The true surface density was also convolved to the same resolution.


\section{Radiation shielding and dust temperature}
\label{sec:law}

Dust in molecular clouds is heated mostly by the interstellar radiation field that arrives from outside the clouds, and locally
by young stars formed within them. The equilibrium temperature of a dust grain is set by the balance between the absorbed and
emitted radiation, and for given dust properties it depends only on the radiation that reaches the grain. This paper considers only
external heating, for which this radiation is attenuated by the material between the grain and the surface of the cloud.
Appendix~\ref{sec:notdo} discusses internal heating.

\subsection{Effective attenuating column}
\label{sec:why}

The external radiation arrives from all directions, and it crosses different amounts of material in each direction. Let $I_{\!\lambda
0}$ be the unattenuated radiation field at a wavelength $\lambda$. Denoting $\Sigma(\hat{n})$ the column of hydrogen molecules
(cm$^{-2}$) that the radiation crosses on its way to the grain along the direction $\hat{n}$, the mean intensity $J_{\lambda}$ that
reaches the grain is
\begin{equation}
  J_{\lambda} = \frac{1}{4\pi} \int_{4\pi} I_{{\lambda}0}\,\exp\left(-\sigma_{\!\lambda}\,\Sigma(\hat{n})\right){\rm d}\Omega,
\label{eq:meanint}
\end{equation}
where $\sigma_{\!\lambda}$ is the extinction cross section per hydrogen molecule. The quantity $\Sigma(\hat{n})$ is the attenuating
column in the direction $\hat{n}$.

Figure~\ref{fig:geometry} illustrates this for the three shapes used to describe structures in clouds. Deep inside a layer, the
radiation arrives almost entirely along the normal. A direction inclined by an angle $i$ to the normal crosses $(\cos i)^{-1}$
times more material, and grazing directions deliver almost no radiation. At the center of a sphere, every direction crosses the
same column, and no direction is preferred. A straight filament resembles a sphere across its axis and a layer along it.

The mean intensity of Eq.~(\ref{eq:meanint}) is an integral over all directions, each with its own column $\Sigma(\hat{n})$. It is
convenient to describe the shielding of a dust grain by a single number, the column that would give the same mean
intensity if it were the same in all directions. With a gray cross section $\sigma$ (see below), this effective attenuating column
$\Sigma_{\rm A}$ is defined by
\begin{equation}
  \Sigma_{\rm A} = - \ln \left\langle \exp\left({-\sigma\,\Sigma\!\left(\hat{n}\right)}\right) \right\rangle_{4\pi\,} \sigma^{-1},
\label{eq:seff}
\end{equation}
where the angle brackets denote averaging over all directions. The exponential describes the fraction of the external radiation
that reaches the grain from the direction $\hat{n}$. For an isotropic external field, the average of this fraction over all
directions is the ratio $J_{\lambda}/I_{\!\lambda 0}$ of Eq.~(\ref{eq:meanint}), so that $\sigma\Sigma_{\rm A} = -\ln
\left(J_{\lambda}/I_{\!\lambda 0}\right)$ is the optical depth that would reduce the radiation reaching the grain to that fraction.

The average in Eq.~(\ref{eq:seff}) is dominated by the least shielded directions, because the exponential suppresses the
contribution of heavily shielded ones. For an infinite layer, the arithmetic mean of $\Sigma(\hat{n})$ is infinite, whereas
$\Sigma_{\rm A}$ remains finite. At the other extreme is the column along the shortest path to the surface, $\Sigma_{\rm min} =
\min_{\hat{n}\,}(\Sigma(\hat{n}))$. No exponential in Eq.~(\ref{eq:seff}) exceeds $\exp\,(-\sigma\Sigma_{\rm min})$, so
$\Sigma_{\rm A} \ge \Sigma_{\rm min}$, with equality only if all the radiation arrived from the least shielded direction. Deep
inside a structure the two nearly agree, because only the directions close to the shortest path still deliver radiation; near a
surface they differ most. At the surface of an optically thick layer $\Sigma_{\rm min} = 0$, whereas half of the directions are
blocked, therefore $\sigma\Sigma_{\rm A} = \ln 2$ and $\Sigma_{\rm A} \approx 7{\times}10^{20}$\,cm$^{-2}$.
Figure~\ref{fig:angular} shows how the average of Eq.~(\ref{eq:seff}) is formed at the midplane of a layer, and how $\Sigma_{\rm
A}$ grows with the total surface density of the line of sight.

The above reasoning contains several simplifications. First, the radiation field outside the cloud was assumed to be isotropic, and
the dust properties to be the same everywhere in the cloud, as in all models (Sect.~\ref{sec:models}). Second, the extinction across the
ultraviolet and optical wavelengths was assumed to be gray, with $A_{V} = \Sigma / (0.94{\times}10^{21}\,{\rm cm}^{-2})$
\citep{Bohlin+1978} and the optical depth $\tau = A_{V} / 1.086 = \sigma\,\Sigma$, where $\sigma = 9.8{\times}10^{-22}$\,cm$^{2}$.
In reality, the extinction decreases with wavelength, so the effective cross section decreases with depth, where the radiation is
redder. The gray $\sigma$ therefore serves only to define $\Sigma_{\rm A}$ as a measure of the shielding. The dust temperature $T$
is related to $\Sigma_{\rm A}$ by fitting the radiative transfer models (Sect.~\ref{sec:relation}), computed with the full
wavelength dependence of the opacity, so that the relation includes the effects of the non-gray extinction.

\begin{figure}
\centering
\includegraphics[width=0.9\columnwidth]{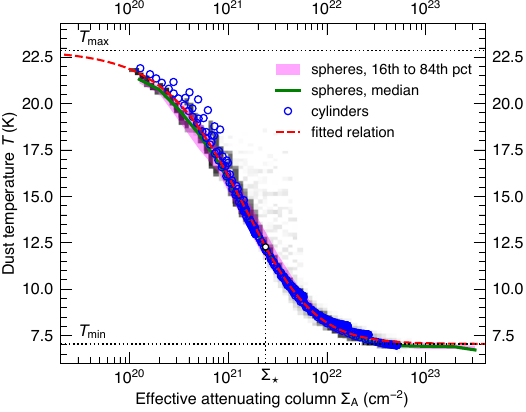}
\caption{Dust temperature against the effective attenuating column $\Sigma_{\rm A}$ in the radiative transfer models. The gray
scale (logarithmic, four orders of magnitude) shows the mass-weighted distribution of the radial shells of the $2086$ models of
cores, with every model given the same total weight. The green line and the magenta band are the weighted median and the 16th to
84th percentiles of the temperature in bins of $0.2$\,dex in $\Sigma_{\rm A}$. The blue circles are the $45$ radii of each of the
$7$ cylinders. The red dashed line is the relation of Eq.~(\ref{eq:law}); the dotted lines mark its parameters $T_{\rm min}$,
$T_{\rm max}$, and $\Sigma_\star$ (white circle).}
\label{fig:shielding}
\end{figure}

\subsection{Dependence of dust temperature $T$ on $\Sigma_{\rm A}$}
\label{sec:relation}

The relation between $\Sigma_{\rm A}$ and $T$ follows from radiative transfer, once the dust properties and the external radiation
field are fixed. The density and the dust temperature of every model are tabulated in radial shells, the cells of its radial grid:
spherical shells for the cores and cylindrical shells for the filaments. The attenuating column of a shell was computed by
integrating the volume number density of hydrogen molecules along many rays, $240$ directions for the cores and $200{\times}180$
directions of equal solid angle for the filaments, and Eq.~(\ref{eq:seff}) was then evaluated by summing over the directions. Two
kinds of shells were not used (Appendix~\ref{sec:grid}): a few innermost shells of the densest cores, which have poor Monte Carlo
statistics, and the outermost shell of every model of a core, whose single temperature is an average over a steep gradient.

More than $10^5$ shells of the $2086$ models of cores and $315$ shells of the $7$ cylinders follow a single relation
(Fig.~\ref{fig:shielding}) that can be fitted with the function
\begin{equation}
  T(\Sigma_{\rm A}) = T_{\rm min} + \left(T_{\rm max} - T_{\rm min}\right)\left(1 + \Sigma_{\rm A}/{\Sigma_\star}\right)^{-\gamma},
\label{eq:law}
\end{equation}
where the fit parameters are $T_{\rm min\!} = 7.0495$\,K, $T_{\rm max\!} = 22.8668$\,K, $\Sigma_{\star\!} =
2.3897{\times}10^{21}$\,cm$^{-2}$, and $\gamma = 1.5969$. The fit minimized the sum of the squared logarithmic differences between
the fitted and the model temperatures. Each shell of a sphere or a cylinder was weighted by its fraction of the mass of its model.
The spheres together and the cylinders together were given the same total weight. The mass-weighted scatter about the relation is
$2.4$\%. The cores and the filaments follow the same relation: on average, the cores are $0.6$\% colder than the relation and the
filaments $0.1$--$1.1$\% warmer. Excluding any single filament changes the correction factor by at most $1.5$\%. Above
$\Sigma_{\rm A\!}\approx 10^{23}$\,cm$^{-2}$, the models contain too little mass to constrain the relation.

\begin{figure*}
\centering
\includegraphics[width=0.70\textwidth]{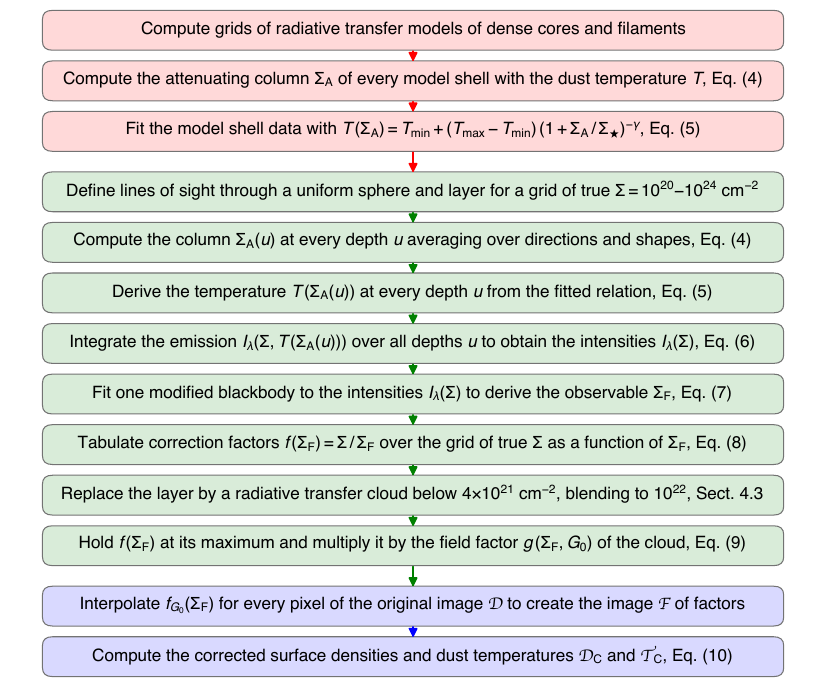}
\caption{Flowchart of the method. The first group is the calibration, which is done once and yields the temperature relation of
Eq.~(\ref{eq:law}). The second is the calculation of Sect.~\ref{sec:factor}, repeated for a grid of true surface densities $\Sigma$,
which yields the table of the correction factor against the fitted surface density $\Sigma_{\rm F}$. Its last two steps calibrate
the low surface densities on a radiative transfer model of a diffuse cloud (Sect.~\ref{sec:diffuse}) and adapt the factor to the
radiation field of the cloud (Sect.~\ref{sec:g0corr}). The third group is what is then done to an image, at any resolution.}
\label{fig:method}
\end{figure*}

The parameters of Eq.~(\ref{eq:law}) have simple meanings (Fig.~\ref{fig:shielding}). The temperature $T_{\rm max}$ is that of dust
reached by unattenuated radiation. The temperature $T_{\rm min}$ is approached when the ultraviolet and optical radiation no longer
reach the dust. The dust is then heated only by the infrared radiation that still penetrates, including the emission of the warmer
dust around it, and by the cosmic microwave background. Between these two temperatures, $\Sigma_\star$ marks the knee of the
relation (white circle in Fig.~\ref{fig:shielding}), where the temperature has fallen to $12.3$\,K, one third of the way from
$T_{\rm min}$ to $T_{\rm max}$. Well above $\Sigma_\star$, the excess of the temperature over $T_{\rm min}$ decreases as
$\Sigma_{\rm A}^{-\gamma}$, so $\gamma$ sets how steeply the temperature approaches $T_{\rm min}$ in dense material.

The size and the concentration of a core do not appear in Eq.~(\ref{eq:law}), because they affect $T$ only by changing $\Sigma_{\rm
A}$. For the same reason, it matters little whether the shielding material belongs to a structure itself or to its surroundings.
Indeed, the cores, embedded in envelopes that differ in $\Sigma$ by a factor of $256$, follow the same relation, and the filaments
embedded in envelopes are colder than it by only $3$--$5$\% (Appendix~\ref{app:embfil}). The scatter of $2.4$\% reflects the
physics that a single gray $\Sigma_{\rm A}$ omits, mainly the wavelength dependence of the extinction, and it would not decrease
with more models.


\section{Correction method}
\label{sec:corr}

\subsection{Correction factor for uniform structures}
\label{sec:factor}

The correction factor $f$ is the ratio of the actual surface density $\Sigma$ of a line of sight to that obtained by fitting a
single-temperature modified blackbody. It was derived by reproducing such a fit for model lines of sight with known $\Sigma =
10^{20}$--$10^{24}$\,cm$^{-2}$. Apart from the calibration of diffuse material (Sect.~\ref{sec:diffuse}), the derivation has no
free parameters.

Calculating $f$ requires a model of the distribution of the material along the line of sight. Two structures of uniform density with
the same surface density $\Sigma$ were adopted: a sphere, seen through its center, and a plane-parallel layer, seen along its
normal. The uniform density ignores the unknown density distributions of the observed structures, so the correction needs no
additional parameters and applies to any structure; its dependence on the density distribution is weak (Sect.~\ref{sec:orient}).
Each line of sight was divided into short segments. The position of a segment is given by $u$, which is the fraction of $\Sigma$
that lies in front of it, from $u = 0$ at the near surface to $u = 1$ at the far surface. The factor was computed in five steps
(Fig.~\ref{fig:method}), separately for each line of sight.

(1) The effective attenuating column $\Sigma_{\rm A}$ of every segment was computed from Eq.~(\ref{eq:seff}), separately for the
sphere and the layer. The two values were averaged for each segment (for the reason given in Sect.~\ref{sec:orient}), which yields
a single profile $\Sigma_{\rm A}(u)$ for the line of sight (Fig.~\ref{fig:geometry}).

(2) The dust temperature of every segment was determined from the relation $T(\Sigma_{\rm A}(u))$ of Eq.~(\ref{eq:law}), shown in
Fig.~\ref{fig:shielding}. The temperature is therefore highest at the two surfaces of the line of sight and lowest in its middle,
where $\Sigma_{\rm A}$ is largest (Fig.~\ref{fig:geometry}).

(3) The intensity $I_{\!\lambda}$ seen along the line of sight was obtained by integrating the emission of all its segments,
\begin{equation}
   I_\lambda(\Sigma) = \kappa_\lambda \eta \muH \mH\,\Sigma \int_0^1 B_\lambda \big(T(\Sigma_{\rm A}(u))\big)\,{\rm d}u,
\label{eq:emission}
\end{equation}
where $\kappa_\lambda$ is the dust opacity per unit mass of dust, $\eta = 0.01$ is the dust-to-gas mass ratio, $\muH = 2.8$ is the
mean molecular weight per hydrogen molecule, and $\mH$ is the mass of a hydrogen atom.

(4) A single modified blackbody was fitted to these intensities exactly as \emph{hires} fits the observed images: over the
wavebands at $160$--$500${\um} and with weights inversely proportional to the squares of the calibration uncertainties, $20$\% at
$160${\um} and $10$\% at $250$--$500${\um} \citep{Konyves+2015}. The fit gave a temperature $T_{\rm F}$, and the surface density
$\Sigma_{\rm F}$ for this line of sight was derived from the intensity $I_{\!\lambda_{\rm R}\!}$ at the reference wavelength 
$\lambda_{\rm R\!}=500${\um}, at which $\Sigma_{\rm F}$ is least sensitive to the temperature (cf. Eq.~(\ref{eq:sensitivity})):
\begin{equation}
   \Sigma_{\rm F}(\Sigma) = I_{\!\lambda_{\rm R}\!}(\Sigma) 
          \left(\kappa_{\lambda_{\rm R}} \eta \muH \mH\,B_{\lambda_{\rm R}\!}(\Teff)\right)^{-1}.
\label{eq:fitted}
\end{equation}
Below, $T_{\rm F}$ and $\Sigma_{\rm F}$ are called the fitted temperature and the fitted surface density, the values that a
single-temperature fit returns.

(5) The correction factor is the ratio of the true and fitted surface densities. A derived image contains $\Sigma_{\rm F}$, not
$\Sigma$, so the factor was tabulated against $\Sigma_{\rm F}$:
\begin{equation}
   f(\Sigma_{\rm F}) = \Sigma / \Sigma_{\rm F}.
\label{eq:factor}
\end{equation}

\begin{figure}
\centering
\includegraphics[width=0.9\columnwidth]{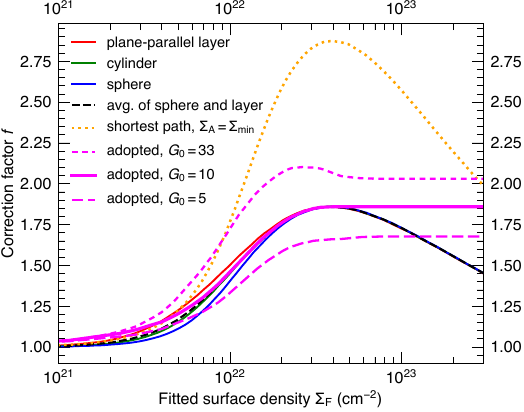}
\caption{Correction factor $f$ as a function of the fitted surface density $\Sigma_{\rm F}$. The curves show the factor at $G_0 =
10$ for three uniform structures (layer, cylinder, and sphere) and for the average of the sphere and the layer. The dotted curve
shows $f$ when $\Sigma_{\rm A}$ is replaced with $\Sigma_{\rm min}$ along the shortest path (Sect.~\ref{sec:why}), which
overestimates the correction factor by up to $55$\% above $10^{22}$\,cm$^{-2}$. The magenta curves are the adopted relations for
$G_0 = 5$, $10$, and $33$ (Eq.~(\ref{eq:factorg0})), calibrated on a radiative transfer model of a diffuse cloud below
$10^{22}$\,cm$^{-2}$ (Sect.~\ref{sec:diffuse}) and with $f$ held at its maximum above ${\sim}4{\times}10^{22}$\,cm$^{-2}$
(Sect.~\ref{sec:factor}).}
\label{fig:relation}
\end{figure}

Figure~\ref{fig:relation} shows the result. For the analytic structures, the factor is within $1$\% of unity below
$10^{21}$\,cm$^{-2}$, where the attenuation is negligible. It rises through the range of surface densities of most of a molecular
cloud. It reaches a maximum of $1.86$ near $4{\times}10^{22}$\,cm$^{-2}$ and then declines to $1.45$ at
$3{\times}10^{23}$\,cm$^{-2}$. The factor is largest when a line of sight contains both a warm outer part, which dominates the
emission, and a cold interior that holds most of the mass (Fig.~\ref{fig:geometry}). The outer part has a nearly fixed surface
density of a few $10^{21}$\,cm$^{-2}$, set by the depth to which the heating radiation penetrates. Up to
${\sim}4{\times}10^{22}$\,cm$^{-2}$, the cold interior grows with $\Sigma$, and so does the bias of the fit. At higher surface
densities, most of the material of a uniform structure has reached the temperature floor $T_{\rm min}$. The cold interior then
dominates the emission as well as the mass, $T_{\rm F}$ approaches $T_{\rm min}$, and the line of sight becomes nearly isothermal
again, so the factor declines toward unity.

The decline of the analytic factor $f(\Sigma_{\rm F})$ at surface densities above that of its maximum is an artifact of the uniform
structures. A concentrated structure has a cold center inside warmer outer parts at any surface density, and the radiative transfer
models require factors of $2.0$--$2.4$ up to their highest surface densities of ${\sim}10^{23}$\,cm$^{-2}$. The factor was
therefore held at its maximum above the surface density at which it is reached, so that it never decreases with $\Sigma_{\rm F}$.
The adopted relation differs from the analytic one in this respect and below $10^{22}$\,cm$^{-2}$, for the reason given in
Sect.~\ref{sec:diffuse}.

\subsection{Weak dependence on shapes and density distributions}
\label{sec:orient}

The correction factor assumes specific shapes of structures, but their extent and density distribution along the line of sight
cannot be determined from the images. Cores are embedded in filaments, filaments are curved and blended with their neighbors, and
everything lies in a fluctuating background cloud. Structures observed in projection may combine unrelated material along the line
of sight \citep{Padoan+2023}. Fortunately, the surface density correction depends little on the adopted shape.

Figure~\ref{fig:relation} shows the correction factor for a uniform sphere, cylinder, and plane-parallel layer of the same
$\Sigma_{\rm F}$. The three agree to within $10$\% everywhere and within $5$\% outside the range
$2.5{\times}10^{21}$--$1.3{\times}10^{22}$\,cm$^{-2}$. At low $\Sigma_{\rm F}$, the attenuation is weak, the line of sight is
nearly isothermal, and every shape gives $f \approx 1$. At high $\Sigma_{\rm F}$, the deepest material is optically thick in every
direction, and the distribution of path lengths over directions no longer matters (Fig.~\ref{fig:geometry}). Shapes matter only in
between, where the factor is still rising. This is why the attenuating columns of the sphere and the layer were averaged in
Sect.~\ref{sec:factor}, and half the difference between their factors (at most $5$\%) was taken as the uncertainty due to the
geometry.

Among uniform structures at least as extended across the line of sight as along it, the sphere and the layer are the two limiting
shapes (Appendix~\ref{app:shape}). The factor for a uniform cylinder seen perpendicular to its axis lies between their factors
(Fig.~\ref{fig:relation}) and is within $1.5$\% of their average, so the average also represents filaments. The factor was computed
for central lines of sight, along the normal of a layer and the diameter of a sphere. Off-center lines of sight through a sphere or
a filament pass closer to its surface. They are warmer and more nearly isothermal than a central line of sight with the same
$\Sigma$, and they are slightly over-corrected. The validation on all pixels of the models includes this effect
(Sect.~\ref{sec:valgrid}). Inclined layers and filaments are over-corrected too (Appendix~\ref{sec:incl}).

The calculation also assumed that each structure has a uniform density. For a plane-parallel layer, in which the density varies
only along the line of sight, this assumption does not matter. Radiation at an angle $i$ to the normal reaches a dust grain at the
depth $u$ through the column $(\cos i)^{-1} u\,\Sigma$ from the front face or $(\cos i)^{-1}(1-u)\,\Sigma$ from the back face,
however the material is distributed. Therefore, $\Sigma_{\rm A}$ and $T$ depend only on $u$ and $\Sigma$, Eq.~(\ref{eq:emission})
holds for any density profile, and two lines of sight with the same $\Sigma$ emit the same spectrum.

This argument holds for a layer, in which radiation reaches the dust only through the material along the line of sight. In a
bounded structure, radiation also reaches the dust from the sides, and only through this effect do the concentration and
arrangement of the material matter; their effect is modest. A sphere with a center-to-edge volume density ratio of $10$ needs a
correction $2$--$5$\% larger than a uniform sphere of the same central surface density. For a ratio of $10^3$, it needs $9$--$20$\%
more, and the difference is largest at $\Sigma \gtrsim 3{\times}10^{22}$\,cm$^{-2}$. This is why the maximum of $1.86$ in Fig.~\ref{fig:relation} remains below
the factors of $2.0$--$2.4$ required by the concentrated models (Sect.~\ref{sec:factor}), and why the centers of cores and the
crests of filaments remain underestimated (Sect.~\ref{sec:valid}).

A structure embedded at an unknown depth in a diffuse cloud is a different case. In the extreme cases, the corrected $\Sigma$ of
such a line of sight is underestimated by $13$\% for a structure in a tenuous cloud, or overestimated by $21$\% for a structure at
a face of a dense cloud. These cases are not typical: near the middle of a cloud, the error is only a few percent, and in the
simulated star-forming region, the flanks of filaments have errors of $-13$ to $6$\% (Sect.~\ref{sec:sim}). Both effects are quantified in Appendix~\ref{app:arrange}
and included in the uncertainties of Appendix~\ref{sec:limits}.

\subsection{Calibration on a diffuse cloud at low surface densities}
\label{sec:diffuse}

The relation $T(\Sigma_{\rm A})$ of Eq.~(\ref{eq:law}) was determined for bounded structures (spheres and cylinders). Most lines of
sight through molecular clouds cross only diffuse material, so the correction factor $f$ was also calibrated on the radiative
transfer model of the diffuse cloud (Sect.~\ref{sec:modcloud}), computed without its central enhancement
(Appendix~\ref{app:simcloud}). For each line of sight (pixel) of this model, a modified blackbody was fitted to the intensities
at $160$--$500${\um}, and the result was compared with the true surface density.

The analytic layer, averaged with the sphere in Sect.~\ref{sec:factor}, does not reproduce the correction factors that the
radiative transfer model of the cloud requires. The layer needs almost no correction below $10^{21}$\,cm$^{-2}$, but the model
cloud needs $5$\% even at $\Sigma_{\rm F} = 3.5{\times}10^{20}$\,cm$^{-2}$ and $15$--$25$\% at $\Sigma_{\rm F} =
(2$--$4.5){\times}10^{21}$\,cm$^{-2}$. The reason is the surface of the cloud, whose outer parts are heated by the unattenuated
ultraviolet radiation from half the sky. They are up to $3$\,K warmer than Eq.~(\ref{eq:law}) predicts, because a single gray cross
section does not represent the heating by the unattenuated ultraviolet radiation. The temperature therefore varies more along a
line of sight through the model cloud than through the analytic layer.

At low $\Sigma_{\rm F}$, the correction factors of the analytic layer were therefore replaced by those of the radiative transfer
model of the cloud. For $\Sigma_{\rm F} < 3.98{\times}10^{21}$\,cm$^{-2}$, the correction factor was set to the average of the
factors for the analytic sphere and the model cloud. Between $3.98{\times}10^{21}$ and $10^{22}$\,cm$^{-2}$, it was blended
smoothly into the average for the analytic sphere and layer, used at higher $\Sigma_{\rm F}$. An extension of the calibration on
the model cloud to higher surface densities was tested and rejected: it improved the accuracy for the cloud by only $2$\%, did not
improve the flanks of the dense filaments in the simulated star-forming region (Sect.~\ref{sec:sim}), and over-corrected dense
cores.

The factor remains a function of the surface density alone for a given radiation field. The bounded spheres and the extended cloud
are the two limits for diffuse material, as the sphere and the layer are for a single structure. Their average divides the
uncertainty between them. The resulting median corrected $\Sigma$ is overestimated by about $2$\% in the uniform envelopes of
the cores and underestimated by $11$\% in the model cloud (Sects.~\ref{sec:valgrid} and \ref{sec:sim}).

\subsection{Adaptation to different radiation fields}
\label{sec:g0corr}

The relation $T(\Sigma_{\rm A})$ of Eq.~(\ref{eq:law}) and the correction factor $f$ were calibrated for $G_0 = 10$. However,
different clouds are heated by radiation of very different strengths. The diffuse material of the molecular clouds listed in
Table~\ref{tab:g0regions} requires fields from $G_0 < 1$ to $G_0 \approx 260$. A stronger field heats the dust to higher
temperatures at all attenuating columns, and it changes the temperature contrast along the line of sight, whose largest value is
$T_{\rm max}/T_{\rm min}$. The correction factor that a line of sight requires therefore depends on the radiation field
(Appendix~\ref{app:field}).

This dependence was quantified with the model grid of embedded cores (Sect.~\ref{sec:modcores}) for $9$ field strengths $G_0 =
0.98$--$483$. The field factor $g(\Sigma_{\rm F}, G_0)$ is defined as the ratio of the mean factor required at $G_0$, as a function
of $\Sigma_{\rm F}$, to that at $G_0 = 10$ (Fig.~\ref{fig:fieldfactor}; see details in Appendix~\ref{app:fieldR}). At $\Sigma_{\rm
F}> 7.1{\times}10^{22}$\,cm$^{-2}$, the grid contains too few pixels to determine $g$, so it was held at its last determined value.
Between the radiation fields, $\log g$ is interpolated linearly in $\log G_0$. The field factor is close to unity in diffuse
material and departs from it most at $\Sigma_{\rm F}\gtrsim 10^{22}$\,cm$^{-2}$. It is largest for $G_0 \approx 50$, and in the
strongest fields it falls below unity at high $\Sigma_{\rm F}$ (Fig.~\ref{fig:fieldfactor}).

\begin{figure}
\centering
\includegraphics[width=0.9\columnwidth]{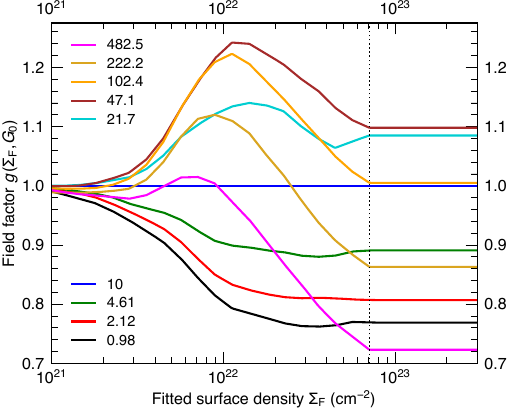}
\caption{Field factor $g(\Sigma_{\rm F}, G_0)$ of Eq.~(\ref{eq:factorg0}) as a function of the fitted surface density $\Sigma_{\rm
F}$. The curves correspond to the $9$ field strengths $G_0$ of the model grid, from the weakest to the strongest. Above
$7.1{\times}10^{22}$\,cm$^{-2}$ (dotted line), $g$ is held constant.}
\label{fig:fieldfactor}
\end{figure}

The surface density correction factor for a cloud in the radiation field with $G_0$ is
\begin{equation}
  f_{G_0}(\Sigma_{\rm F}) = g(\Sigma_{\rm F}, G_0) \,\max_{\Sigma^{\prime} \le \Sigma_{\rm F}} f(\Sigma^{\prime}),
\label{eq:factorg0}
\end{equation}
where the maximum holds the factor for uniform structures at its maximum (Sect.~\ref{sec:factor}). The field factor is not held at
its maximum (Fig.~\ref{fig:fieldfactor}), because its decline in strong fields follows from the radiative transfer models and is
not an artifact of uniform structures. The field strength $G_0$ is a single number for a cloud. It is the value that the models
require to reproduce the observed temperatures, an effective field strength for the model dust, which can differ from the physical
field. It is estimated from the temperatures of the diffuse material of the whole map, with the procedure of
Appendix~\ref{app:fieldest}. It is not read from the temperature of each pixel, which is ambiguous (Appendix~\ref{app:tcorr}). The
correction therefore still depends on the surface density alone, and $G_0$ is an input parameter of the method, like the set of
wavebands.

\subsection{Correction of surface density and temperature images}
\label{sec:apply}

A surface density image derived by single-temperature fitting is corrected by multiplying it by the image $\mathcal{F} \equiv
f_{G_0}(\mathcal{D})$ of correction factors (Eq.~(\ref{eq:factorg0})),
\begin{equation}
  \Dimc = \mathcal{F} \Dim, \quad
  \Timc = T_0 \left(\ln\left(1 + \mathcal{F}\left(\exp\left(T_0/\Tim\right) - 1\right)\right)\right)^{-1},
\label{eq:correction}
\end{equation}
where $T_0 = h_{\rm P} c/ (\lambda_{\rm R} k_{\rm B}) = 28.78$\,K, with $\lambda_{\rm R} = 500${\um}. The temperatures $\Timc$ are
the (lower) dust temperatures at which $\Dimc$ gives the same emission at $500${\um} as the fitted $\Dim$ and $\Tim$. For an
optically thin medium, this requires $B_{\lambda_{\rm R}\!}(\Timc) = B_{\lambda_{\rm R}\!}(\Tim)/\mathcal{F}$
(Eqs.~(\ref{eq:emission})--(\ref{eq:factor})), and $B_{\lambda}(T) \propto \left(\exp\left(T_0/T\right) - 1\right)^{-1}$ gives
$\Timc$ of Eq.~(\ref{eq:correction}). Only the Planck function at this wavelength is inverted, not the image, hence $\Timc$
preserves the resolution of $\Dim$.

By design, the correction factor $f_{G_0}(\Sigma_{\rm F})$ is a function of only two quantities ($\Sigma_{\rm F}$ and $G_0$). The
factor $f$ is computed for single lines of sight through the analytic structures and the model cloud and does not depend on the
angular resolution. However, the field factor $g$ and the model temperatures used to estimate $G_0$ of an observed cloud
(Appendix~\ref{app:fieldest}) were obtained from \emph{hires} images of the models. When no estimate of $G_0$ is available, the
method assumes $G_0 = 10$. This paper uses the images $\Dim_{13.5}$, the finest that are usually available, because the even finer
\emph{hires} images need the observed images at $70$ and $100${\um}, which are usually too noisy in cold molecular clouds.

The correction method applies to surface density images at any angular resolution. Applied to the \emph{hires} images of the
subdivision grid (Sect.~\ref{sec:modcores}) at $O = 8.4$--$36.3{\arcsec}$ with their own factors, it restores the median total
surface density to $0.99$ of the truth and the median core mass to $0.92$--$1.00$. The factors $\mathcal{F}_{36.3}$,
applied to $\Dim_{13.5}$, give core masses lower by about $4$\% (Table~\ref{tab:valgrid}).

Correcting the image $\Dim_{13.5}$ reconstructed by the original \emph{hires} method \citep{Menshchikov2021method} cannot undo one
effect of the single-temperature fits inside it. Its base image and differential terms are derived with the temperatures
$\Tim_{\!n}$ fitted at the resolutions $O_{n}$ ($n = 1, 2, 3$) of the $250$, $350$, and $500${\um} wavebands ($18.2$, $24.9$,
and $36.3{\arcsec}$). A cold structure that these beams do not resolve is diluted in them, its temperature is overestimated, and
the differential terms contribute too little at its center. The structure becomes wider and fainter in $\Dim_{13.5}$, and
$\mathcal{F}_{13.5}$ raises its peak but does not restore its shape.

The improved \emph{hires}, called simply \emph{hires} below, therefore largely removes this broadening by correcting the surface
densities at each of these resolutions. The fit at $O_{n}$ gives the surface density $\Dim_{n}$, derived from its longest waveband
$\lambda_{n}$, and the factors $\mathcal{F}_{\!n} = f_{G_0}(\Dim_{n})$ for the set of wavebands of that fit ($160$--$250$,
$160$--$350$, or $160$--$500${\um}, respectively). Each surface density derived from an image $\mathcal{I}_{\!\lambda}$ with
$\Tim_{\!n}$, in the base image and in the differential terms of all wavebands, is multiplied by $\mathcal{F}_{\!n}$,
\begin{equation}
  \Dim_{n{\rm C}\lambda} = \mathcal{F}_{n}\,\mathcal{I}_{\!\lambda}
    \left(\kappa_{\lambda} \eta \muH \mH\, B_{\lambda}(\Tim_{\!n})\right)^{-1}.
\label{eq:hirescorr}
\end{equation}
The temperatures are not lowered to match the corrected surface densities, because the surface densities derived from the images at
shorter wavelengths would then rise by much more than $\mathcal{F}_{n}$, as $B_\lambda(T)$ is more sensitive to the temperature
there. The factors of the two finer-resolution fits ($18.2$ and $24.9{\arcsec}$) above $5{\times}10^{21}$\,cm$^{-2}$ and their
field factors were calibrated on the radiative transfer models, because the relations of uniform structures do not hold for these
sets of wavebands (Appendix~\ref{app:hirescal}). The factors of the finer-resolution fits are larger than those of the coarsest
one, and they would amplify the noise of the images. The fitted temperatures are therefore filtered except for their significant
structures, the factors of the finer-resolution fits are applied only to the significant structures of their differential terms,
and the ratio of the corrected to the uncorrected image is limited to at least $1$ and filtered over $3{\times}3$ pixels
(Appendix~\ref{app:hiresnoise}). Unless $G_0$ is given, it is estimated at the coarsest resolution (Appendix~\ref{app:fieldest})
and used at all three.

With this significant improvement, \emph{hires} restores the median half-maximum width $H_{13.5}$ of the barely resolved cores in
the simulated star-forming region (Sect.~\ref{sec:modcloud}) to $1.03$ of the truth, compared with $1.24$ when the image of the
original \emph{hires} is corrected with $\mathcal{F}_{13.5}$, and raises their peaks from $0.44$ to $0.53$ of the truth. Their
masses, $0.61$ and $0.60$ of the truth, remain underestimated, because the factors are evaluated at the resolutions $O_{n}$ of the
three fits, which do not resolve them. Elsewhere in this paper, $\Dim_{13.5}$ denotes the uncorrected image of \emph{hires}. Unless
stated otherwise, it is corrected by multiplying it by $\mathcal{F}_{13.5}$ (Eq.~(\ref{eq:correction})), whereas $\Dim_{13.5{\rm
C}}$ denotes the image corrected within \emph{hires} (Eq.~(\ref{eq:hirescorr})).

The correction method is implemented in the \emph{Fortran} utility \emph{hicorrect}, which belongs, like \emph{hires}, to the
source and filament extraction method \emph{getsf} and is available on its
webpage\footnote{\url{https://irfu.cea.fr/Pisp/alexander.menshchikov/} and\\ \url{https://amenshch.github.io/getsf/}}. It corrects
any surface density image given to it, together with its temperature image, using Eq.~(\ref{eq:correction}). The \emph{hires}
script in \emph{getsf} was improved accordingly: each run of \emph{hires} now gives the corrected and the uncorrected images at all
resolutions and their ratios, the effective correction factors. The corrected images must not be corrected again
(Sect.~\ref{sec:needs}).

\subsection{Requirements of the correction method}
\label{sec:needs}

The correction must be applied before a surface density image is separated into its structural components, such as sources,
filaments, and their backgrounds \citep[e.g., with \emph{getsf},][]{Menshchikov2021method}, because a dust grain is shielded by the
entire column along its line of sight. If a background is subtracted first, the factor is evaluated at too low a surface density,
and the structure is strongly under-corrected. For the same reason, the correction must never be applied to an image that is
already corrected, or to a true surface density.

One condition applies when the correction is used outside \emph{hires}. The correction factor $f$ of Eq.~(\ref{eq:factor}) depends
on the wavebands and the weights of the fit (Sect.~\ref{sec:factor}), because $\Sigma_{\rm F}$ depends on both, and the default
factor was computed for those that \emph{hires} uses ($160$--$500${\um}, weighted by their calibration uncertainties). With the
default factor, at $\Sigma > 10^{22}$\,cm$^{-2}$, an image fitted with equal weights would be under-corrected by $6$--$15$\%, one fitted
without $160${\um} would be over-corrected by $12$--$21$\%, and one whose fit includes $70$ or $100${\um} would be under-corrected
by up to $43$\%. The factor $f$ cannot be replaced by a correction derived from the photometry itself, which barely reveals the
mixing of temperatures (Appendix~\ref{app:colors}).

Nevertheless, the correction method can be applied to images derived with other wavebands or weights. In this case, the code
computes the analytic factor $f$ (Sect.~\ref{sec:factor}) for the specified wavebands and weights. The calibration on the diffuse
model cloud (Sect.~\ref{sec:diffuse}) is available for $7$ sets of wavebands: $160$--$500${\um} with the default or equal weights,
$250$--$500${\um}, $100$--$500${\um}, and $70$--$500${\um}, as well as $160$--$350$ and $160$--$250${\um} with the default weights,
used in the two finer-resolution fits of \emph{hires} (Sect.~\ref{sec:apply}). The field factor was determined with the default set
($160$--$500${\um} with the default weights) and the two finer-resolution fits of \emph{hires} (Appendix~\ref{app:hirescal}). For
$160$--$500$ and $250$--$500${\um}, it is accurate to within $5$\% in fields $G_0 \lesssim 50$ and to within $16$\% in the
strongest fields. The effects of noise and of calibration errors are discussed in Appendix~\ref{sec:calerr}.


\section{Validation of the method}
\label{sec:valid}

The correction was tested on radiative transfer models, in which the true surface densities and dust temperatures are known. The
tests used the grid of cores embedded in uniform envelopes, the isolated filaments, and the simulated star-forming region, in which
a cloud, filaments, and cores overlap along the lines of sight (Sect.~\ref{sec:models}). All these models were computed with $G_0 =
10$, hence $g = 1$ in Eq.~(\ref{eq:factorg0}). Tests of other field strengths are described in Appendix~\ref{app:fieldR}.

\subsection{Tests on the models of cores}
\label{sec:valgrid}

The correction was validated on the subdivision grid (Sect.~\ref{sec:modcores}) of $1815$ radiative transfer models of embedded
spherical cores, which were not used to fit the relation of Eq.~(\ref{eq:law}). The uncorrected images $\Dim_{13.5}$ of the
embedded cores were corrected (Sect.~\ref{sec:apply}) and compared with the true surface density at the same resolution.

\begin{figure}
\centering
\includegraphics[width=0.9\columnwidth]{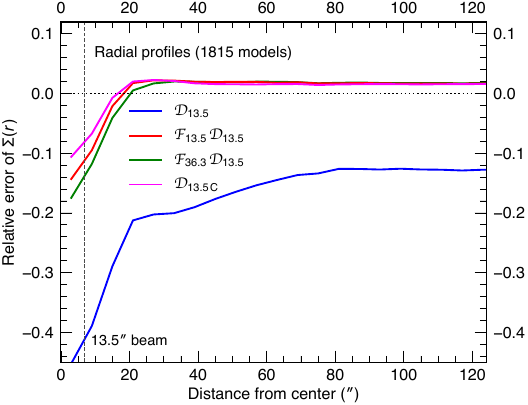}
\caption{Test of the correction method on the radiative transfer models of embedded cores. The median relative error of the surface
density (Sect.~\ref{sec:valgrid}) over the $1815$ models is shown as a function of the distance from the core center, for the
uncorrected images of \emph{hires} ($\Dim_{13.5}$), the same images corrected with $\mathcal{F}_{13.5}$ or $\mathcal{F}_{36.3}$,
and those corrected within \emph{hires} ($\Dim_{13.5{\rm C}}$, Sect.~\ref{sec:apply}). The dashed line marks $O/2$ for $O =
13.5{\arcsec}$.}
\label{fig:valgrid}
\end{figure}

The total $\Sigma$ was integrated over the true footprint of each core, the contour at $1$\% of its peak value in the true image at
$O = 13.5{\arcsec}$. The core mass $M$ was measured after subtracting the background, taken as the median surface density in a ring
$15{\arcsec}$ wide just outside the footprint. Table~\ref{tab:valgrid} gives the accuracy ratios of the total $\Sigma$ and of $M$,
together with the relative errors of $\Sigma$ around the core centers (within $6{\arcsec}$) and at $21{\arcsec}$, and
Fig.~\ref{fig:valgrid} shows the radial profile of the error.

\begin{table}
\caption{Validation of the correction method on the radiative transfer models of embedded spherical cores.}
\label{tab:valgrid}
\centering
\begin{tabular}{@{}l@{\hspace{6pt}}c@{\hspace{6pt}}c@{\hspace{6pt}}c@{\hspace{6pt}}c@{}}
\hline\hline
\noalign{\smallskip}
\,Image\tablefootmark{\,a} & Total\tablefootmark{\,b} & Core mass $M$\tablefootmark{\,c} &\!\!\! Center\tablefootmark{\,d}
&\!\!\! $21{\arcsec}$\tablefootmark{\,e}\\
\noalign{\smallskip}
\hline
\noalign{\smallskip}
\,$\Dim_{13.5}$                     & 0.78 (0.56--0.93) & 0.61 (0.44--0.85) &\!\!\!\! $-0.45$ &\!\!\!\! $-0.21$\,\\
\,$\mathcal{F}_{13.5\,}\Dim_{13.5}$ & 0.99 (0.91--1.02) & 0.96 (0.70--1.10) &\!\!\!\! $-0.14$ &\!\!\!\! \phantom{0}$0.02$\,\\
\,$\mathcal{F}_{36.3\,}\Dim_{13.5}$ & 0.98 (0.90--1.02) & 0.92 (0.66--1.08) &\!\!\!\! $-0.17$ &\!\!\!\! \phantom{0}$0.01$\,\\
\,\emph{hires}                      & 0.99 (0.91--1.03) & 1.00 (0.72--1.14) &\!\!\!\! $-0.11$ &\!\!\!\! \phantom{0}$0.02$\,\\
\noalign{\smallskip}
\hline
\end{tabular}
\tablefoot{These $1815$ models were not used to fit the relation of Eq.~(\ref{eq:law}).
\tablefoottext{a}{The uncorrected images of \emph{hires} before the correction and after it, with $\mathcal{F}_{13.5}$ or
$\mathcal{F}_{36.3}$, and those corrected within \emph{hires} (Sect.~\ref{sec:apply}).}
\tablefoottext{b}{The accuracy ratio of the total $\Sigma$ over the true model footprint: the median over the models, with
the 16th and 84th percentiles in parentheses.}
\tablefoottext{c}{The accuracy ratio of $M$, for the $1750$ models in which it can be measured: the median and
percentiles as in (\emph{b}).}
\tablefoottext{d}{The relative error of $\Sigma$ at the core centers (median over the pixels within $6{\arcsec}$), as the median 
over the models.}
\tablefoottext{e}{The same as (\emph{d}) at $21{\arcsec}$ from the center (in the ring at $18$–$24{\arcsec}$).}
}
\end{table}

\begin{table*}
\caption{Validation of the correction method on the radiative transfer models of isolated cylindrical filaments.}
\label{tab:cyl}
\centering
\begin{tabular}{@{}l@{\hspace{5pt}}ccc@{\hspace{16pt}}ccc@{\hspace{16pt}}cccc@{\hspace{16pt}}cccc@{}}
\hline\hline
\noalign{\smallskip}
\,\,$\Sigma_0$ (cm$^{-2}$)\tablefootmark{\,a} & \multicolumn{3}{c}{\!\!\!\!\!\!\!\!\!Crest\tablefootmark{\,b}}
 & \multicolumn{3}{c}{\!\!\!\!\!\!\!\!$\Lambda$\tablefootmark{\,c}}
 & \multicolumn{4}{c}{\!\!\!\!\!\!\!\!$H_{13.5}$ (${\arcsec}$)\tablefootmark{\,d}}
 & \multicolumn{4}{c}{$\alpha_{13.5}$\tablefootmark{\,e}}\,\,\\
\noalign{\smallskip}
\cline{2-4}\cline{5-7}\cline{8-11}\cline{12-15}
\noalign{\smallskip}
\,\, & unc. & corr. &\!\!\! \emph{hires} & unc. &\!\!\! corr. &\!\!\! \emph{hires} & true &\!\!\!\!\! unc. &\!\!\!\!\! corr. & \!\!\!\!\emph{hires} & true &\!\!\! unc. &\!\!\! corr. &\!\!\!\! \emph{hires}\,\,\\
\noalign{\smallskip}
\hline
\noalign{\smallskip}
\,\,$3{\times}10^{21}$                  & 0.86 &\!\!\! 0.94 &\!\!\! 0.95 & 0.96 &\!\!\! 1.01 &\!\!\! 1.01 & 48 &\!\!\!\!\! \phantom{0}58 &\!\!\!\!\! 55 &\!\!\!\!\! 54 & 0.89 &\!\!\! 0.88 &\!\!\! 0.90 &\!\!\! 0.89\,\,\\
\,\,$1{\times}10^{22}$                  & 0.66 &\!\!\! 0.83 &\!\!\! 0.85 & 0.87 &\!\!\! 0.97 &\!\!\! 0.97 & 48 &\!\!\!\!\! \phantom{0}71 &\!\!\!\!\! 61 &\!\!\!\!\! 59 & 0.89 &\!\!\! 0.81 &\!\!\! 0.87 &\!\!\! 0.86\,\,\\
\,\,$3{\times}10^{22}$                  & 0.50 &\!\!\! 0.81 &\!\!\! 0.84 & 0.75 &\!\!\! 0.94 &\!\!\! 0.94 & 48 &\!\!\!\!\! \phantom{0}79 &\!\!\!\!\! 60 &\!\!\!\!\! 56 & 0.89 &\!\!\! 0.70 &\!\!\! 0.85 &\!\!\! 0.84\,\,\\
\,\,$5{\times}10^{22}$                  & 0.46 &\!\!\! 0.81 &\!\!\! 0.84 & 0.68 &\!\!\! 0.94 &\!\!\! 0.94 & 48 &\!\!\!\!\! \phantom{0}75 &\!\!\!\!\! 60 &\!\!\!\!\! 57 & 0.89 &\!\!\! 0.67 &\!\!\! 0.87 &\!\!\! 0.86\,\,\\
\,\,$1{\times}10^{23}$                  & 0.42 &\!\!\! 0.78 &\!\!\! 0.81 & 0.60 &\!\!\! 0.93 &\!\!\! 0.93 & 48 &\!\!\!\!\! \phantom{0}68 &\!\!\!\!\! 63 &\!\!\!\!\! 59 & 0.89 &\!\!\! 0.70 &\!\!\! 0.89 &\!\!\! 0.88\,\,\\
\,\,$3{\times}10^{22}$, $\beta=2$       & 0.50 &\!\!\! 0.80 &\!\!\! 0.83 & 0.73 &\!\!\! 0.93 &\!\!\! 0.93 & 47 &\!\!\!\!\! \phantom{0}72 &\!\!\!\!\! 57 &\!\!\!\!\! 53 & 1.07 &\!\!\! 0.86 &\!\!\! 1.02 &\!\!\! 1.01\,\,\\
\,\,$3{\times}10^{22}$, $H=80{\arcsec}$ & 0.53 &\!\!\! 0.88 &\!\!\! 0.89 & 0.71 &\!\!\! 0.95 &\!\!\! 0.95 & 85 &\!\!\!\!\! 122           &\!\!\!\!\! 92 &\!\!\!\!\! 89 & 0.80 &\!\!\! 0.59 &\!\!\! 0.76 &\!\!\! 0.76\,\,\\
\noalign{\smallskip}
\hline
\end{tabular}
\tablefoot{The $7$ filaments have $\beta = 1.75$ and intrinsic $H = 40{\arcsec}$, except where noted (cf. Table~\ref{tab:cylpar}),
and were convolved to $O = 13.5{\arcsec}$. The columns give the uncorrected images of \emph{hires} (unc.), the same images 
corrected with $\mathcal{F}_{13.5}$ (corr.), and those corrected within \emph{hires} (Sect.~\ref{sec:apply}).
\tablefoottext{a}{The true surface density on the axis.}
\tablefoottext{b}{The accuracy ratio of the surface density on the axis.}
\tablefoottext{c}{The accuracy ratio of the linear density within $\pm300{\arcsec}$.}
\tablefoottext{d}{The half-maximum width of the true profile and of the profiles of the three images.}
\tablefoottext{e}{The slope $\alpha = -{\rm d}\log\Sigma/{\rm d}\log r$ between $20$ and $120{\arcsec}$ from the crest, for the same profiles.}
}
\end{table*}

\begin{figure*}
\centering
\includegraphics[width=0.83\textwidth]{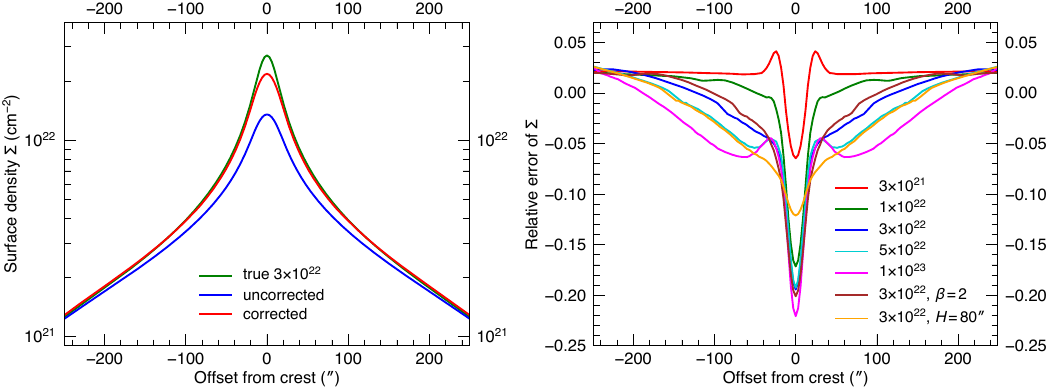}
\caption{Test of the correction method on the isolated cylindrical filaments. The images were reconstructed by \emph{hires} at $O =
13.5{\arcsec}$ and then corrected. \emph{Left}: The profile across the cylinder with $3{\times}10^{22}$\,cm$^{-2}$ on its axis,
true (convolved to the beam), uncorrected, and corrected. \emph{Right}: The relative error of the corrected surface density across
all $7$ cylinders, labeled by their surface density $\Sigma_{0}$ on the axis. Each profile is the median over the middle part of
the cylinder.}
\label{fig:cylinders}
\end{figure*}

The uncorrected $\Dim_{13.5}$ contains a median $78$\% of the true total $\Sigma$ and $61$\% of the true $M$, and the correction
restores them to $99$\% and $96$\% (Table~\ref{tab:valgrid}). Beyond $15{\arcsec}$ from the center, where the uniform envelope
dominates, the corrected $\Sigma$ is overestimated by about $2$\% (Fig.~\ref{fig:valgrid}), because the calibration of
Sect.~\ref{sec:diffuse} slightly over-corrects it. An underestimation of $14$\% remains at the core centers. No correction that
depends on $\Sigma_{\rm F}$ alone can remove it, because the center of a core is colder than the center of a uniform structure with
the same $\Sigma$, on which the correction is based, and the fitted surface density does not reveal this. The images corrected
within \emph{hires} (Sect.~\ref{sec:apply}) give the same median total $\Sigma$, a median $M$ higher by $5$\%, an underestimation
of $11$\% at the core centers, and an over-correction ring around them (at $0.25$--$0.75$ of the true $H_{13.5}$) weaker by
${\sim}45$\%.

The errors of individual models are larger: the corrected $M$ is underestimated by more than $30$\% for one-sixth of the cores and
overestimated by more than $10$\% for another one-sixth. Cores with contrasts above $10$ (the ratio of the peak $\Sigma$ to the
background value) have cold interiors that leave their masses underestimated by $18$\%, whereas nearly uniform cores with contrasts
below $1.5$ are overestimated by $4$\%. This spread cannot be removed by a factor of $\Sigma_{\rm F}$ alone, because cores with the
same $\Sigma_{\rm F}$ differ in how their temperature varies along the line of sight. The median error of $4$\% is much smaller
than the effect of a footprint with its radius under- or overestimated by a quarter, which changes the median mass by $-15$\% and
$10$\% (Appendix~\ref{app:footprint}).

\begin{figure*}
\centering
\includegraphics[width=0.97\textwidth]{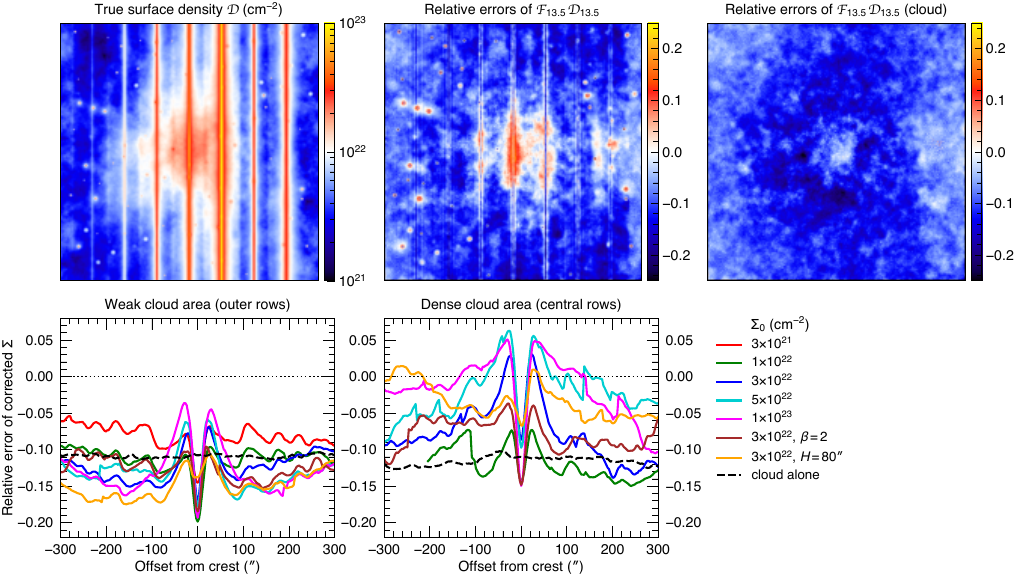}
\caption{Simulated star-forming region, composed of radiative transfer models of a cloud, $7$ filaments, and $96$ cores.
\emph{Upper}: The true surface density $\Dim$ at $O = 13.5{\arcsec}$, the relative error of the corrected surface density
$\mathcal{F}_{13.5}\Dim_{13.5}$, and the same for a region that contains the cloud alone. \emph{Lower}: The relative error across
each filament, as the median over the outer rows of the region, where the cloud is tenuous, and over its central rows, where the
cloud is dense. The profiles, with the cores masked, are labeled by the surface density $\Sigma_{0}$ on the axis of each filament,
and the dashed curves show the cloud alone at the same positions.}
\label{fig:simsky6}
\end{figure*}

\subsection{Tests on the models of filaments}
\label{sec:cyl}

The correction method was also validated on the radiative transfer models of the $7$ isolated cylindrical filaments of
Sect.~\ref{sec:modfil}. Their uncorrected images $\Dim_{13.5}$, derived with \emph{hires} from the simulated emission, were
corrected with the factors $\mathcal{F}_{13.5}$ and compared with the true surface density at the same resolution. They are
isolated, so their profiles are not affected by any background. Table~\ref{tab:cyl} and Fig.~\ref{fig:cylinders} give the results,
measured on the median profile over the middle $3$\,pc of each cylinder.

Before the correction, the crests of the filaments are underestimated by $14$\% for the least dense filament and by $58$\% for the
densest (Table~\ref{tab:cyl}), and the profiles are too wide and too shallow, because the crest is suppressed much more than the
wings (Fig.~\ref{fig:cylinders}). After the correction, the linear densities $\Lambda$ are within $7$\% of the truth and the slopes
$\alpha_{13.5}$ of the profiles within $0.05$. The crests remain underestimated by $6$--$22$\%, and the widths of the $6$ filaments
with true $H_{13.5} = 47$--$48{\arcsec}$ (intrinsic $H = 40{\arcsec}$) are overestimated by $15$--$31$\%, because the axis of a
filament (like the center of a core) is colder than the middle of a uniform structure with the same $\Sigma$. Beyond
${\sim}20{\arcsec}$ from the crest, the corrected profiles are within $8$\% of the truth (Fig.~\ref{fig:cylinders}). The images
corrected within \emph{hires} (Sect.~\ref{sec:apply}) give almost the same results (Table~\ref{tab:cyl}), because these filaments
are wider than even the largest beam of its fits and are not broadened by them.

\subsection{Tests on the simulated star-forming region}
\label{sec:sim}

The simulated star-forming region (Sect.~\ref{sec:modcloud}) imitates a region observed with \emph{Herschel}, with a cloud, $7$
filaments, and $96$ cores that overlap along the lines of sight. Its uncorrected image $\Dim_{13.5}$ and that of the same region
with the cloud alone were corrected with the factors $\mathcal{F}_{13.5}$ and compared with the true surface densities at the same
resolution.

Figure~\ref{fig:simsky6} shows the relative error of the corrected surface density over the region, for the cloud alone, and across
the filaments. The total $\Sigma$ of the region is corrected from $0.66$ to $0.92$ of the truth.
This correction used the true $G_0 = 10$; with the field estimated from the images ($G_0 \approx 3$, Appendix~\ref{app:fieldest}),
the total is $0.82$ of the truth. The cloud alone remains underestimated by $6$\% at $10^{21}$\,cm$^{-2}$ and by $14$\% at
$10^{22}$\,cm$^{-2}$, a consequence of the average of Sect.~\ref{sec:diffuse}, which gives half the weight to the sphere.

In the outer parts of the region, where the cloud has $\Sigma \approx (2$–$5){\times}10^{21}$\,cm$^{-2}$, the crests of the
filaments are underestimated by $14$–$20$\% and their flanks by $4$–$13$\%. The underestimation of the flanks and of the outer
wings is approximately the same as that of the cloud alone. In the center, where the cloud reaches
$(2$--$3){\times}10^{22}$\,cm$^{-2}$, the flanks of the dense filaments have errors of $-11$ to $6$\%. The background of the
filaments in \object{Aquila}, $6{\times}10^{21}$--$10^{22}$\,cm$^{-2}$ as estimated by \emph{getsf}, lies between those of the
outer parts and of the center, so the errors of the filament flanks in such a region should lie between ${-}13$ and $6$\%.

\subsection{Remaining errors in $\Dimc$ and $\Timc$}
\label{sec:base}

Two kinds of structure cannot be corrected well by a factor that depends on the surface density alone. The first kind includes the
centers of concentrated structures (Sects.~\ref{sec:valgrid} and \ref{sec:cyl}). For the poorly resolved cores with $H_{13.5} < 2
O$ \citep{Menshchikov+Zhang2026}, half of the grid, the centers remain underestimated by $31$\% in the median and by more than
$59$\% for one-sixth of them, and they are surrounded by a ring over-corrected by $5$\%, because the beam spreads their cold
centers over an area of lower $\Sigma$. Their median corrected mass is $0.81$ of the truth, against $1.06$ for the better resolved
cores. The second kind includes superposed structures of very different temperatures (Sect.~\ref{sec:sim} and
Appendix~\ref{app:tcorr}).

The corrected temperature images $\Timc$ were compared with the model mass-weighted temperatures $\langle T\rangle$ at the same
resolution. Over the footprints of the cores and the profiles of the filaments, the fitted temperatures $\Tim$ overestimate
$\langle T\rangle$ by $1.5$ and $1.8$\,K, whereas both $\Timc$ and the temperatures corrected within \emph{hires} overestimate it
by only $0.3$ and $0.5$\,K (medians). At the centers of the cores and on the crests of the filaments, the overestimates are $2.4$
and $2.7$\,K for $\Tim$, $0.6$ and $0.8$\,K for $\Timc$, and $0.5$ and $0.7$\,K within \emph{hires}. For the radiative transfer
model of the cloud (Appendix~\ref{app:simcloud}), fitted at its $12{\arcsec}$ cells, the correction lowers the overestimate from
$0.8$--$2.2$ to $0.5$--$0.8$\,K.

The corrected temperatures inherit the remaining errors of the corrected surface densities. Even with the true $\Sigma$, $\Timc$
would overestimate the mass-weighted temperature by $0.1$--$0.25$\,K, because the convex Planck function, averaged over the
temperatures mixed along a line of sight and within the beam, corresponds to a higher temperature. In addition, any remaining
underestimation of $\Dimc$ raises $\Timc$ (Eq.~(\ref{eq:correction})): an error of $10$\% raises it by $0.33$--$0.67$\,K for $T =
10$--$15$\,K. The two contributions account for the overestimates of $\Timc$ to within $0.1$\,K over the footprints of the cores
and on the filaments, and to within $0.2$\,K at the centers of the cores (medians). The accuracy of the corrected temperatures is
therefore set by that of the corrected surface densities.


\begin{figure*}
\centering
\includegraphics[width=0.80\textwidth]{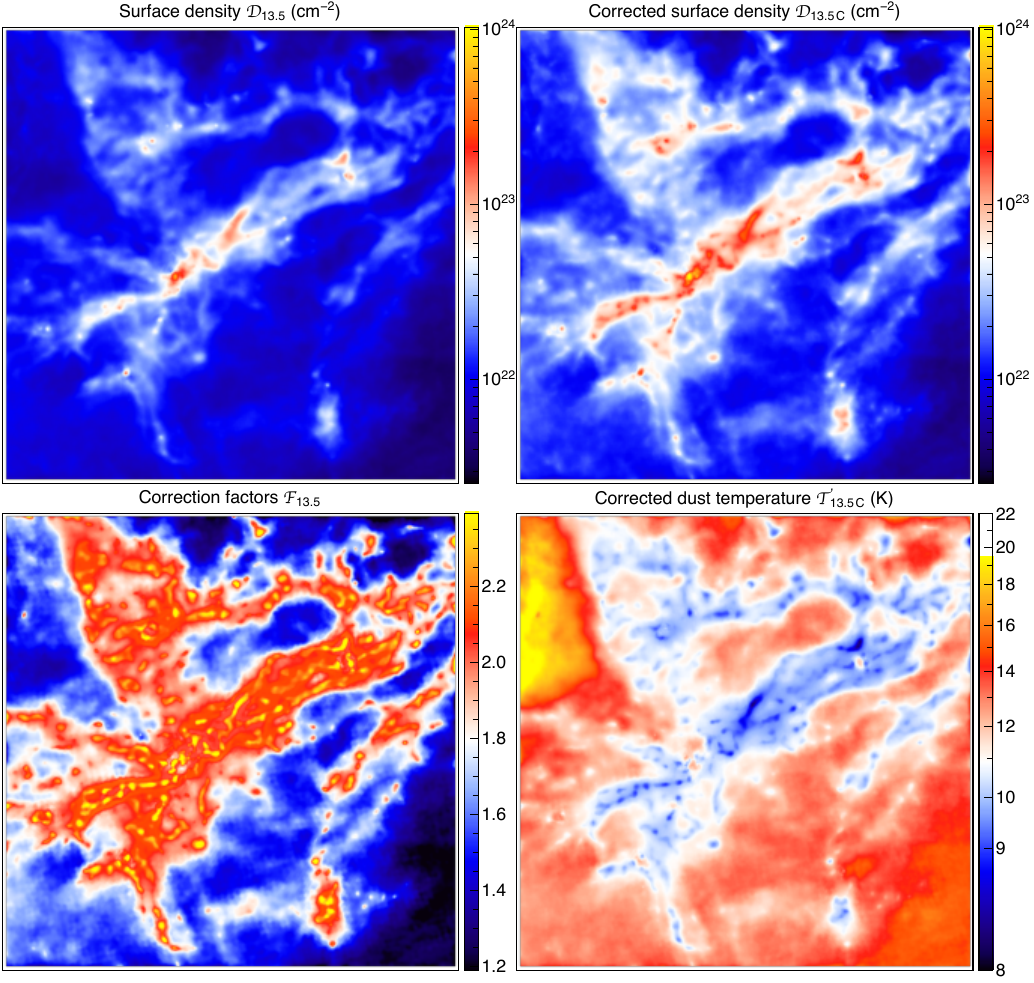}
\caption{Dense area of \object{Aquila} at $O = 13.5{\arcsec}$, corrected for the radiation field $G_0 = 33$. The images show the
surface densities before and after the correction (on a common scale), the effective correction factors, and the corrected dust
temperatures (Sect.~\ref{sec:aquila}).}
\label{fig:aquila}
\end{figure*}

\section{Application to the Aquila cloud}
\label{sec:aquila}

The correction method was applied to a dense area of the \object{Aquila} star-forming region ($31\arcmin{\times}31\arcmin$,
centered at $\alpha_{2000} = 18^{\rm h}29^{\rm m}54.4^{\rm s}$, $\delta_{2000} = -1\degr59\arcmin47\arcsec$) observed for the
\emph{Herschel} Gould Belt survey \citep{Andre+2010, Konyves+2015}. The high-resolution surface density image $\Dim_{13.5}$ with
$625{\times}625$ pixels of $3{\arcsec}$ was derived with \emph{hires} using the observed images at wavelengths of $160$, $250$,
$350$, and $500${\um}. The image was corrected within \emph{hires} (Sect.~\ref{sec:apply}) at every pixel,
including those toward protostars (Appendix~\ref{sec:notdo}). The effective factor $\mathcal{F}_{13.5}$ is the ratio
$\Dim_{13.5{\rm C}}/\Dim_{13.5}$ of the corrected to the uncorrected image (Fig.~\ref{fig:aquila}).

The strength $G_0$ of the radiation field of the cloud was estimated by \emph{hicorrect} with the procedure of
Appendix~\ref{app:fieldest}, from the diffuse material of the entire \object{Aquila} region, containing $2.9{\times}10^{7}$ pixels.
The observations require a field strength $G_0 \approx 33$, with $G_0 = 26$ and $40$ from the 16th and 84th percentiles of the
fitted temperature. The correction method therefore used $G_0 = 33$ in Eq.~(\ref{eq:factorg0}), about $3$ times the field adopted
in the calibration of the method.

The median correction factor over the area is $1.70$. The factor is $1.20$--$2.31$ for $98$\% of the pixels, so the correction is
significant everywhere in the image, and the total $\Sigma$ increases by a factor of $1.89$ ($1.63$ if $G_0 = 10$ were assumed).
The distribution of surface densities in $\Dim_{13.5}$ changes more than the median factor suggests, because the correction factor
rises with $\Sigma$. The numbers of pixels with values above $10^{22}$, $3{\times}10^{22}$, and $10^{23}$\,cm$^{-2}$ increase by
factors of $1.8$, $5.2$, and $8.9$, respectively. This affects quantities defined above a given surface density, such as the mass
of dense gas above the threshold for the formation of prestellar cores \citep{Andre+2010, Konyves+2015}.

Figure~\ref{fig:aquila} shows the images before and after the correction, together with $\mathcal{F}_{13.5}$ and $\Tim_{13.5\rm
C}$. The corrected temperature $\Tim_{13.5\rm C}$ (Eq.~(\ref{eq:correction})) has a median of $12.2$\,K and 1st and 99th
percentiles of $9.4$ and $18.6$\,K, against a median of $15.0$\,K for the uncorrected $\Tim_{13.5}$. The correction factor is
smallest in the diffuse material between the structures and largest along the crests of the filaments and at the cores, so the
correction raises the contrast of the image as well as its overall level. The warm corner in the upper left of $\Tim_{13.5\rm C}$
is the edge of the \ion{H}{ii} region of the massive \object{W40} cluster \citep{Konyves+2015}, where $G_{0} = 33$, adopted for the
whole cloud, underestimates the local field (Appendices~\ref{app:fieldest} and \ref{sec:field}).

\section{Conclusions}
\label{sec:conclusions}

Surface densities commonly derived from \emph{Herschel} images by single-temperature fitting of each pixel are underestimated
wherever the dust temperature varies along the line of sight, by more than a factor of $2$ in the densest material. The observed
colors cannot correct this (Appendix~\ref{app:colors}), so the correction method is based on radiative transfer models.

A single relation $T(\Sigma_{\rm A})$ of Eq.~(\ref{eq:law}) between the dust temperature and the effective attenuating column
reproduces the temperatures of $2086$ models of embedded cores and $7$ models of filaments with a scatter of $2.4$\%. It gives the
correction factor $f(\Sigma_{\rm F})$ of Eq.~(\ref{eq:factor}) as an explicit function of the fitted surface density, nearly
independent of the shapes of structures and calibrated at low surface densities on a model of a diffuse cloud. The field factor $g$
of Eq.~(\ref{eq:factorg0}) extends it to radiation fields with $G_0 = 0.98$--$483$. The relation and the factors, available at the
CDS, may also be useful wherever the dust temperatures of externally heated clouds are needed.

The correction applies to images at any angular resolution (tested at $8.4$--$36.3{\arcsec}$). For $1815$ models of cores not used
in the calibration, it raises the median core mass from $0.61$ to $0.96$ of the truth (to $1.00$ in the images corrected within
\emph{hires}); for $7$ isolated filaments, it restores the linear densities to $0.93$--$1.01$; for a simulated star-forming region,
it raises the total $\Sigma$ from $0.66$ to $0.92$. Masses of cores can therefore be measured in corrected images, instead of
fitting a single modified blackbody to their integrated fluxes, which suffers from the same bias. Applied within \emph{hires}, the
correction also largely removes the broadening of poorly resolved structures: in the simulated region, the median width of such
cores is $1.03$ of the truth instead of $1.24$. The corrected temperatures overestimate the mass-weighted temperatures of the
models by only $0.3$\,K over the footprints of cores and $0.5$\,K over the profiles of filaments, instead of $1.5$ and $1.8$\,K for
the fitted ones.

The centers of cores and the crests of filaments remain underestimated by $14$\% in the median and by $6$--$22$\%, respectively,
because they are colder than the uniform structures with the same $\Sigma$ on which the correction is based. The masses of poorly
resolved cores also remain underestimated. The flanks of filaments embedded in a cloud remain underestimated by $4$--$13$\% where
the cloud is tenuous and have errors of $-11$ to $6$\% where it is dense.

In a dense area of \object{Aquila} ($G_0 \approx 33$), the correction raises the total $\Sigma$ by a factor of $1.89$, and the
corrected temperatures, consistent with the corrected $\Sigma$ at the same resolution, have a median of $12.2$\,K instead of
$15.0$\,K. The errors of the method itself are ${\sim}20$\% in diffuse material and ${\sim}25$\% in dense structures. Including the uncertainties of the
radiation field, of $T_{\rm min}$, and of the \emph{Herschel} calibration raises them to ${\sim}30$\% and ${\sim}50$\%, and the
corrected temperatures are uncertain by ${\sim}2$\,K (Appendix~\ref{sec:accuracy}). The uncertainty of the dust opacity adds another
factor of ${\sim}1.5$--$2$.

\begin{acknowledgements}
The images of the molecular clouds used in this work were downloaded from the \textit{Herschel} Science
Archive\footnote{\url{http://archives.esac.esa.int/hsa/whsa/}} and then prepared by Guo-Yin Zhang. The images were obtained in the
\textit{Herschel} Gould Belt Survey (HGBS\footnote{\url{http://gouldbelt-herschel.cea.fr}}) (PI: Ph.\,Andr{\'e}),
HOBYS\footnote{\url{http://hobys-herschel.cea.fr}} (PI: F.\,Motte, A.\,Zavagno, S.\,Bontemps), and A-CMC (PI: P.\,Harvey) projects.
HGBS and HOBYS are the \textit{Herschel} Key Projects jointly carried out by SPIRE Specialist Astronomy Group 3 (SAG3), scientists
of several institutes in the PACS Consortium (e.g., CEA Saclay, INAF-IAPS Rome, LAM/OAMP Marseille), and scientists of the
\textit{Herschel} Science Center (HSC).
\end{acknowledgements}

\bibliographystyle{aa}
\bibliography{hicorrect}


\appendix
\nolinenumbers

\section{Details of the radiative transfer models}
\label{app:rtmodels}

\subsection{Embedded spherical cores}
\label{sec:grid}

Each core was modeled as a Bonnor--Ebert sphere embedded in a uniform spherical envelope, heated from outside by the interstellar
radiation field and computed with \emph{radmc-3d} (Sect.~\ref{sec:models}). Three sets of models were computed: the main grid of
$2086$ models, used to fit the relation $T(\Sigma_{\rm A})$ of Eq.~(\ref{eq:law}); the subdivision grid of $1815$ models, for the
tests of Sect.~\ref{sec:valgrid}; and a grid of $339$ models computed in $9$ radiation fields (Appendix~\ref{app:field}). All
models were computed in one dimension, with $10^9$ photon packets, on a radial grid of $50$ shells. The relative widths $\Delta
r/r$ of the inner $35$ shells, which extended to $1.3$ radii of the core, decreased outward by a factor of $7$--$23$, to resolve
its density gradient. The relative widths of the outer $15$ shells increased and then decreased again to the same value at the
outer edge of the envelope, to resolve the steep temperature gradient there.

The main grid varied three parameters: the surface density of the embedding envelope, $\Sigma_{\rm env} =
3.75{\times}10^{20}$--$9.6{\times}10^{22}$\,cm$^{-2}$, in $9$ values spaced by $0.30$\,dex; the mass of the core, $M_{\rm BE} =
0.0016$--$31\,M_{\odot}$, in $26$ values spaced by $0.17$\,dex; and the half-maximum width of its surface density profile, $H =
0.003$--$0.25$\,pc, in $19$ values spaced by $0.11$\,dex. Only the models whose peak surface density exceeded that of the envelope
by at least $5$\% were computed. The center-to-edge volume density ratios of the $2086$ computed models were $\rho_{\rm
C}/\rho_{\rm E} = 1.04$--$2.1{\times}10^{3}$.

The attenuating columns of Eq.~(\ref{eq:seff}) were computed by integrating the density along rays. For the spherical shells of the
models, a direction $\hat{n}$ is defined by its angle $\psi$ to the outward radial direction at the dust grain. The $240$ values of
$\psi$ were spaced uniformly and weighted by $\sin\psi$, proportional to the solid angle that each represents.

Few photon packets of the Monte Carlo calculation arrived near the centers of the densest cores, so the temperatures of their
innermost shells scattered widely. A shell among the $10$ innermost ones was rejected, together with all the shells at smaller
radii, if its temperature differed by more than $10$\% from the median of the $5$ consecutive shells centered on it. The rejected
shells were $1.8$\% of all shells and contained a negligible fraction of the mass. The outermost shell of every model was also
rejected. In the envelopes with high $\Sigma_{\rm env}$, it was optically thick to the heating radiation, and its single Monte
Carlo temperature was an average over a steep temperature gradient.

The parameters of the models of the subdivision grid had values between those of the main grid, and these models were not used to
fit the relation $T(\Sigma_{\rm A})$. The footprint of a core (Sect.~\ref{sec:valgrid}) contained more than $99.9$\% of its mass.
For $65$ models of the subdivision grid, the mass of the core could not be measured. The $96$ cores of the simulated star-forming
region (Sect.~\ref{sec:modcloud}) were taken from the main grid. Each core was placed where the surface density of the cloud,
averaged over the size of the model, agreed with $\Sigma_{\rm env}$ of the model within a factor of $2^{1/2}$. The emission of
their envelopes, computed with an empty volume in place of the core, was subtracted in the same way as for the filaments
(Appendix~\ref{app:embfil}).

The grid of $9$ radiation fields repeated $305$ of the models of the main grid, together with $34$ models at an additional value of
$\Sigma_{\rm env} = 1.92{\times}10^{23}$\,cm$^{-2}$. They were computed for the strengths $G_0 = 0.98$--$483$, spaced by
$0.34$\,dex. The weakest field is that of \citet{Black1994} alone, without the hot component.

\subsection{Isolated cylindrical filaments}
\label{app:isofil}

The cylinders were computed with \emph{radmc-3d} on an axisymmetric grid in spherical coordinates, with $400$ cells in radius and
$480$ cells in the polar angle. The axis of the cylinder was along the polar axis, and the grid covered both sides of the equatorial
plane. The grid was refined in radius toward the axis and in polar angle toward the equatorial plane, which crosses the middle of
the cylinder. The temperatures from the Monte Carlo calculation were averaged over the middle part of the cylinder, in bins of the
distance $r$ from the axis, which removed most of the Monte Carlo noise. The isolated cylinders were computed with $2{\times}10^9$
photon packets. The parameters of the $8$ cylinders are listed in Table~\ref{tab:cylpar}. The width $h$ of each model was chosen to
give the required width $H$ of its surface density profile (Sect.~\ref{sec:modfil}).

\begin{table}[ht!]
\caption{Parameters of the isolated cylindrical filaments.}
\label{tab:cylpar}
\centering
\begin{tabular}{lccc}
\hline\hline
\noalign{\smallskip}
$\Sigma_0$ (cm$^{-2}$)\tablefootmark{\,a} & $\beta$\tablefootmark{\,b} & $h$ (${\arcsec}$)\tablefootmark{\,b}
& $H$ (${\arcsec}$)\tablefootmark{\,c} \\
\noalign{\smallskip}
\hline
\noalign{\smallskip}
$3{\times}10^{21}$ & $1.75$ & $20.3$ & $40$ \\
$1{\times}10^{22}$ & $1.75$ & $20.3$ & $40$ \\
$3{\times}10^{22}$ & $1.75$ & $20.3$ & $40$ \\
$5{\times}10^{22}$ & $1.75$ & $20.3$ & $40$ \\
$1{\times}10^{23}$ & $1.75$ & $20.3$ & $40$ \\
$2{\times}10^{23}$ & $1.75$ & $20.3$ & $40$ \\
$3{\times}10^{22}$ & $2.00$ & $23.7$ & $40$ \\
$3{\times}10^{22}$ & $1.75$ & $42.5$ & $80$ \\
\noalign{\smallskip}
\hline
\end{tabular}
\tablefoot{The filament with $\Sigma_0 = 2{\times}10^{23}$\,cm$^{-2}$ was marginally optically thick at $100${\um} and was 
therefore not used.
\tablefoottext{a}{The surface density on the axis.}
\tablefoottext{b}{The slope and the half-maximum width of the profile $\rho(r)$ of Eq.~(\ref{eq:fdens}).}
\tablefoottext{c}{The half-maximum width of the profile $\Sigma(r)$.}
}
\end{table}

The attenuating columns of Eq.~(\ref{eq:seff}) were computed by treating each filament as an infinite cylinder with the same
profile. A direction $\hat n$ is defined by its angle $\theta$ to the axis and by the angle $\phi$ between its projection onto the
cross-section and the outward radial direction at the dust grain. The $200$ values of $\cos\theta$ and the $180$ values of $\phi$
were spaced uniformly, so that all directions represent equal solid angles. The mirror symmetry of \emph{radmc-3d} about the
equatorial plane was not used, because it underestimated the temperatures. With the symmetry, a test sphere computed on a
two-dimensional grid was colder by $0.6$--$1.1$\,K than the same sphere computed in one dimension, like the cores, whereas without
it the two agreed within $0.15$\,K.

\begin{figure*}[ht!]
\centering
\includegraphics[width=0.9\columnwidth]{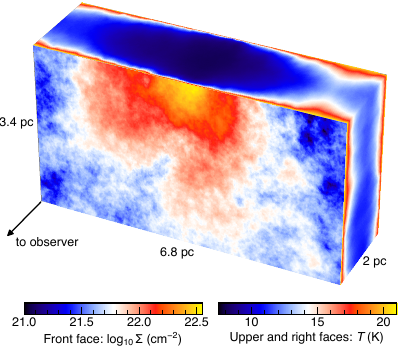} \hspace{0.5cm}
\includegraphics[width=0.9\columnwidth]{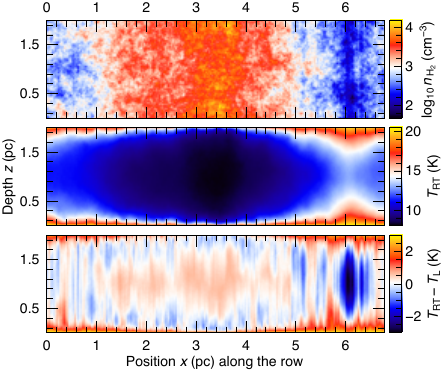}
\caption{Radiative transfer model of the cloud. \emph{Left}: Composite view, seen from the side of the observer. The front face is
the surface density map $\Sigma(x,y)$ of the lower half of the mapped area, without the margins, oriented as in
Fig.~\ref{fig:simsky6}. The upper and right faces are slices along the line of sight through the middle row and the rightmost
column of the map, showing the dust temperatures $T(x,z)$ and $T(y,z)$. \emph{Right}: The slice through the middle row, showing the
number density $n_{\rm H_2}(x,z)$, the dust temperature $T_{\rm RT}(x,z)$ of the model, and the difference $T_{\rm RT} - T_{\rm L}$
from the temperature of the uniform layer with the same $\Sigma$ in each column.}
\label{fig:cube3d}
\end{figure*}

\subsection{Embedded cylindrical filaments}
\label{app:embfil}

For use in the simulated star-forming region (Sect.~\ref{sec:modcloud}), each filament (Appendix~\ref{app:isofil}) was embedded in
a cylindrical envelope representing the cloud around it and recomputed with \emph{radmc-3d}. The envelope had a uniform density
between $R = 0.5$\,pc and $R_{\rm env} = 1.0$\,pc, and the cylinder had a length of $10.3$\,pc, longer than the region, so that its
ends were outside the images. The filaments were oriented vertically in the images, and the surface density of the envelope through
its axis was set from that of the simulated cloud (Sect.~\ref{sec:modcloud}, Appendix~\ref{app:simcloud}), row by row, so that the
filament was shielded as at its place in the cloud. A cylindrical envelope shields the axis less than a cloud layer of the same
surface density, because the layer also strongly attenuates the radiation arriving close to its plane. The envelope was therefore
made denser than the cloud by a factor of $1.3$--$1.6$, depending on the surface density of the cloud, so that the mean intensity
at the axis was the same as at the middle depth of the simulated cloud. The temperatures were averaged along the axis in a sliding
window $0.2$\,pc long, short enough for them to follow the variations of the envelope surface density. The embedded filaments were
computed with $10^9$ photon packets. Runs with $8{\times}10^9$ packets gave the same temperatures within $0.02$\,K and the same
intensities $I_{\lambda}$ within $0.3$\%.

Each model was imaged twice: once in full, and once with the density of the filament set to zero while all temperatures were kept,
which leaves a cavity in the envelope. The difference gives the emission of the filament alone, with the rim-brightened background
of the envelope \citep[Appendix~B]{Menshchikov2016} subtracted exactly. It was then added to the emission of the cloud.

The relation of Eq.~(\ref{eq:law}), fitted to the isolated cylinders and the cores, was also tested on filaments embedded in
uniform envelopes with surface densities of $(2.8$--$4.3){\times}10^{21}$\,cm$^{-2}$ through the axis. At the same $\Sigma_{\rm
A}$, they are colder than the relation by $3$--$5$\% and than the isolated cylinders by $4$--$5$\%, on average.

\subsection{Diffuse three-dimensional cloud}
\label{app:simcloud}

The diffuse cloud was modeled with three-dimensional radiative transfer calculations by \emph{radmc-3d} on a Cartesian grid. Its
projection is the input map $\Sigma(x,y)$ (Sect.~\ref{sec:modcloud}), with scale-free fluctuations (power spectrum $P(k) \propto
k^{-3}$) and a median surface density of ${\sim}3{\times}10^{21}$\,cm$^{-2}$. To represent the large denser areas of real clouds,
the map was multiplied by $1 + 5\,(1 + (\vartheta/600{\arcsec})^2)^{-0.75}$, where $\vartheta$ is the angular distance from its
center, a factor of $6$ at the center declining as $\vartheta^{-1.5}$ at large distances (Fig.~\ref{fig:simsky6}). The enhanced map
was the cloud of the simulated region and set the envelopes of the embedded filaments (Appendix~\ref{app:embfil}), whereas the
calibration of Sect.~\ref{sec:diffuse} used the map without the enhancement. The map was averaged into cells of $12{\arcsec}$ and
extended by mirror reflection with margins of $2$\,pc, which kept the heating through the sides of the box away from the mapped
area.

The volume density was constructed with log-normal fluctuations. A Gaussian random field $G(x,y,z)$ with a variance of $1$ and the
same power spectrum as the map, but in three dimensions, filled a box $2$\,pc deep and was transformed into the log-normal field
$\zeta = \exp\,(s\,G - s^2/2)$ with $s = 0.5$, which gives $\zeta$ a mean value of $1$. It was normalized in each column to the
map, $\rho(x,y,z) = \zeta\,\Sigma(x,y)/\!\int \zeta\,{\rm d}z'$, so that the projection of the box is exactly the map, whereas the
density varies along every line of sight. The box had $712{\times}712{\times}132$ cells ($10.8{\times}10.8{\times}2.0$\,pc) and was
computed with $8{\times}10^{10}$ photon packets. The correction factors that this model gives (Sect.~\ref{sec:diffuse}) do not
depend on these choices: models with a density uniform along each line of sight, with fewer photon packets, or with cells of
$24{\arcsec}$ gave the same factors within $0.1$\%.

Figure~\ref{fig:cube3d} illustrates the model cloud. Its parts near the front and back surfaces are up to $3$\,K warmer than the
uniform layer of the same $\Sigma$ (Sect.~\ref{sec:diffuse}), whereas columns of low $\Sigma$ between dense regions are up to
$2$\,K colder, being shielded from the side by their dense neighbors. The emission of the model at $160${\um} is up to $1.5$ times
that of the uniform layer with the same $\Sigma$. Because the image of the simulated region has $3{\arcsec}$ pixels, finer than the
$12{\arcsec}$ cells of the model, the intensity of each pixel was computed for a uniform layer with its $\Sigma$ and multiplied in
each band by the ratio of the intensities of the model and the layer, interpolated from the cells to the pixels.

\section{Structure along lines of sight}
\label{app:arrange}

The fit of pixel intensities is biased by the whole distribution of dust temperatures along the line of sight. The correction
method (Sect.~\ref{sec:factor}) replaces this distribution by those along the central lines of sight of a uniform layer (its
normal) and a uniform sphere (its diameter) with the same $\Sigma$, and averages the results.

\subsection{Spheres and layers as limiting shapes}
\label{app:shape}

\begin{figure*}[ht!]
\centering
\includegraphics[width=0.9\textwidth]{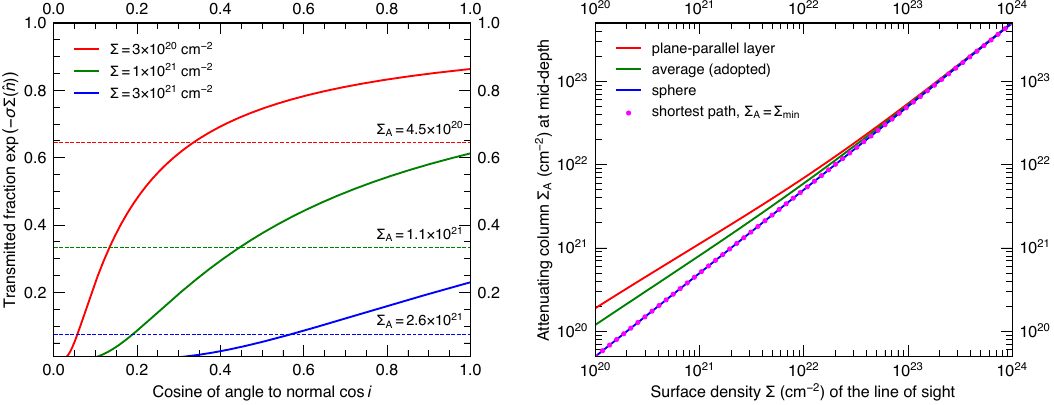}
\caption{Attenuation of the external radiation in uniform layers and spheres. \emph{Left}: The transmitted fraction
$\exp\left(-\sigma\Sigma(\hat n)\right)$ for a dust grain at the middle depth of a plane-parallel layer, against the cosine of the
angle $i$ to the normal, for three total surface densities. The dashed lines mark the angular means, labeled with the effective
attenuating column $\Sigma_{\rm A}$ of Eq.~(\ref{eq:seff}) that gives the same mean intensity. \emph{Right}: $\Sigma_{\rm A}$
against the total surface density $\Sigma$ of the line of sight, for the layer, the sphere, and their adopted average, with the
shortest-path column $\Sigma_{\rm A} = \Sigma_{\rm min}$ for comparison.}
\label{fig:angular}
\end{figure*}

The cylinder in Fig.~\ref{fig:relation} shows that the correction factors $f$ for the sphere and the layer are indeed the lower and
upper limits for other shapes: the factor for the cylinder lies between them at every surface density, within $5$\% of that for the
sphere and within $6$\% of that for the layer. The layer is an extreme case because it is unbounded across the line of sight. A
whole range of directions near the plane of the layer does not deliver radiation, however thin the layer is
(Fig.~\ref{fig:angular}). In a bounded structure, the path to the boundary is finite in every direction, and every direction
delivers some radiation. 

The sphere is the opposite extreme among structures not elongated along the line of sight: with a given central $\Sigma$, the
column from the center of a sphere to its surface is the same in every direction, whereas in the other structures it is larger in
directions away from the line of sight. The center of the sphere is therefore the least shielded. The correction factors of uniform
structures of other such shapes lie between the two limits. The method averages the attenuating columns of the two limiting shapes
(Sect.~\ref{sec:factor}), so the error due to the shape of such a structure is at most ${\sim}5$\%.

A structure elongated along the line of sight, such as a filament seen close to its axis, is shielded less than the sphere with the
same central $\Sigma$ and is over-corrected (Appendix~\ref{sec:incl}). The outer parts of an extended cloud
(Sect.~\ref{sec:diffuse}) and the concentration of the material (Appendix~\ref{app:concentr}) can also move the required correction
factor outside these limits.

\subsection{Centrally concentrated structures}
\label{app:concentr}

In a layer, the density profile along the normal has no effect on the correction factor $f$ (Sect.~\ref{sec:orient}), because a
slanted path from a grain crosses the same sequence of densities as the path along the normal. In a bounded structure, a slanted
path from a grain away from the center crosses the structure along a chord that passes at a different distance from the center, and
therefore through different densities. Its column depends on the density profile, and the concentration of the material can affect
$f$ only through such paths. The effect was evaluated on a sphere with the density profile $\rho(r) \propto (1 + r^2/a^2)^{-1}$.
The sphere was normalized so that the column through its center was equal to the surface density $\Sigma$ of the uniform sphere it
was compared with, and $a$ was set by the center-to-edge density ratio $\rho_{\rm C}/\rho_{\rm E}$. The positions along the central
line of sight were weighted by the density there, as in the emission. For each position, the column $\Sigma(\hat{n})$ was
integrated along the ray to the boundary in every direction $\hat{n}$, and $\Sigma_{\rm A}$ was obtained from Eq.~(\ref{eq:seff}).

\begin{table}[ht!]
\caption{Correction factor required by the central line of sight of a sphere of the given central surface density, for four
center-to-edge density ratios $\rho_{\rm C}/\rho_{\rm E}$.}
\label{tab:concentr}
\centering
\begin{tabular}{lcccc}
\hline\hline
\noalign{\smallskip}
$\Sigma$ (cm$^{-2}$) & \multicolumn{4}{c}{$\rho_{\rm C}/\rho_{\rm E}$} \\
\noalign{\smallskip}
\cline{2-5}
\noalign{\smallskip}
 & $1$ & $10$ & $10^2$ & $10^3$ \\
\hline
\noalign{\smallskip}
$5{\times}10^{21}$ & $1.093$ & $1.133$ & $1.169$ & $1.189$ \\
$1{\times}10^{22}$ & $1.276$ & $1.335$ & $1.409$ & $1.460$ \\
$3{\times}10^{22}$ & $1.699$ & $1.756$ & $1.892$ & $2.039$ \\
$1{\times}10^{23}$ & $1.835$ & $1.881$ & $1.981$ & $2.165$ \\
\noalign{\smallskip}
\hline
\end{tabular}
\end{table}

Table~\ref{tab:concentr} shows that a concentrated sphere always requires a larger correction factor than the uniform sphere with
the same central surface density. In a concentrated sphere, a larger fraction of the mass lies near the center, where the
attenuating column $\Sigma_{\rm A}$ is largest and the dust is coldest. The single-temperature fit therefore underestimates its
surface density more. For $\rho_{\rm C}/\rho_{\rm E} = 10$ and $10^{3}$, the required correction factors are larger by $2$--$5$\%
and $9$--$20$\%, respectively. A correction based on uniform structures therefore under-corrects the central line of sight of a
concentrated structure and never over-corrects it.

\begin{figure*}[ht!]
\centering
\includegraphics[width=0.9\textwidth]{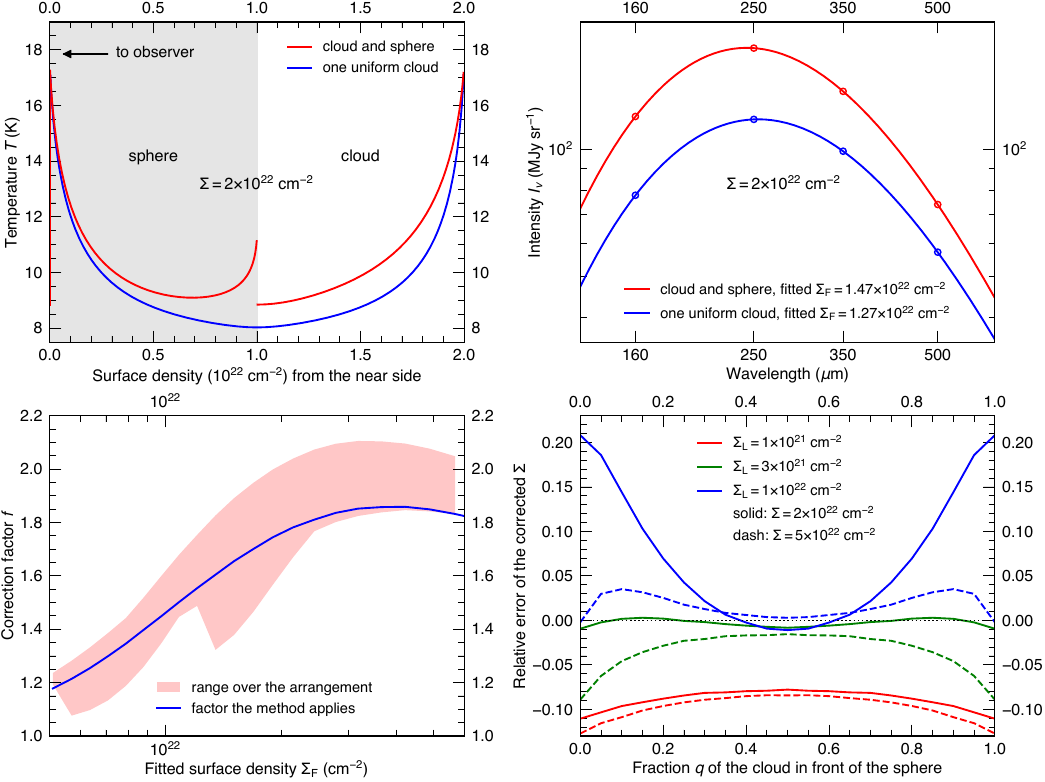}
\caption{Superposition of a uniform cloud and a uniform sphere. \emph{Upper left}: The dust temperature $T$ along a line of sight
with $\Sigma = 2{\times}10^{22}$\,cm$^{-2}$ through the uniform structure that the method assumes (blue) and through a cloud and a
sphere sharing that $\Sigma$ equally, with the sphere at the near side of the cloud (red, $q = 0$). \emph{Upper right}: Their
intensities $I_{\!\lambda}$, with $\Sigma_{\rm F}$ from a modified blackbody fit. \emph{Lower left}: The factor $f$ that the method
applies and the range of factors that composite lines of sight require, against $\Sigma_{\rm F}$, for cloud surface densities
$\Sigma_{\rm L} = 10^{21}$, $3{\times}10^{21}$, and $10^{22}$\,cm$^{-2}$ and all positions of the sphere. The upper edge of the
range corresponds to the most tenuous cloud, and the lower edge to the denser clouds with the sphere near their surface. Each cloud
is included only for $\Sigma > 1.6\,\Sigma_{\rm L}$ (hence the steps). \emph{Lower right}: The relative errors of the corrected
$\Sigma$ against the fraction $q$ of the cloud in front of the sphere, for the same $\Sigma_{\rm L}$ and total $\Sigma =
2{\times}10^{22}$ and $5{\times}10^{22}$\,cm$^{-2}$.}
\label{fig:superposition}
\end{figure*}

\subsection{Two superposed components}
\label{app:twocomp}

A denser structure at an unknown depth in a cloud was modeled as a uniform sphere of central surface density $\Sigma_{\rm S}$
embedded in a plane-parallel layer of surface density $\Sigma_{\rm L}$, with a fraction $q$ of the layer in front of the sphere ($q
= 0$ places the sphere in front of the whole cloud, $q = 1$ behind it). A direction at the angle $\psi$ to the line of sight,
measured from the direction toward the observer, shields a dust grain of the cloud at the fractional column depth $u$ (from the
front of the cloud) with $u\,\Sigma_{\rm L}/|\cos\psi|$ toward the observer and $(1-u)\,\Sigma_{\rm L}/|\cos\psi|$ away from it.
For a grain at the position $z$ along the diameter of the sphere (from $-1$ to $1$ in units of its radius, positive toward the
observer), the direction crosses the column $(\Sigma_{\rm S}/2)\,((1 - z^2\sin^2\psi)^{1/2} - z\cos\psi)$ of the sphere and the
column $q\,\Sigma_{\rm L}/|\cos\psi|$ of the cloud toward the observer or $(1-q)\,\Sigma_{\rm L}/|\cos\psi|$ away from it. Adding
the two columns in each direction and averaging over $\psi$ as in Eq.~(\ref{eq:seff}), with the weight $\sin\psi$, gives
$\Sigma_{\rm A}$ and the temperature of each grain (Eq.~(\ref{eq:law})). A modified blackbody fitted to the summed emission of the
cloud and the sphere (Eq.~(\ref{eq:emission})), as in Sect.~\ref{sec:factor}, gives $\Sigma_{\rm F}$ of the composite line of
sight, whose true value is $\Sigma = \Sigma_{\rm L} + \Sigma_{\rm S}$, and the corrected value $f(\Sigma_{\rm F})\,\Sigma_{\rm F}$.

In the example of Fig.~\ref{fig:superposition}, with surface densities $\Sigma_{\rm L} = \Sigma_{\rm S} = 10^{22}$\,cm$^{-2}$ and
$q = 0$, the sphere is heated from the front and the sides, so the line of sight is warmer than the uniform structure that the
method assumes. The fit gives $\Sigma_{\rm F} = 1.47{\times}10^{22}$\,cm$^{-2}$ instead of $1.27{\times}10^{22}$\,cm$^{-2}$, and
the applied factor $f = 1.64$, instead of the required $1.36$, overestimates $\Sigma$ by $21$\%. The sphere stands for any dense
structure in a cloud, such as a core or a filament seen across its axis. For all $\Sigma_{\rm L}$ and positions of the sphere, the
error at its center ranges from $-13$ to $21$\%. In a dense cloud that contributes a large part of the total $\Sigma$, the sphere
is over-corrected. Near the front or the back of the cloud, it is shielded from one side only and is warmer than assumed, whereas
near the middle the error is only a few percent. In a tenuous cloud ($\Sigma_{\rm L} = 10^{21}$\,cm$^{-2}$, $5$\% of the total
$\Sigma$), the warm cloud raises the fitted temperature, whereas the sphere remains cold, and the line of sight is under-corrected
by $8$--$13$\% at any depth. In the dense center of the simulated region (Sect.~\ref{sec:sim}), the flanks of filaments are
over-corrected by at most $6$\%, because the filaments are shielded as at the middle depth of the cloud, where the analytic error
is also only a few percent.

\section{Calibration for different radiation fields}
\label{app:field}

\begin{figure*}[ht!]
\centering
\includegraphics[width=0.9\textwidth]{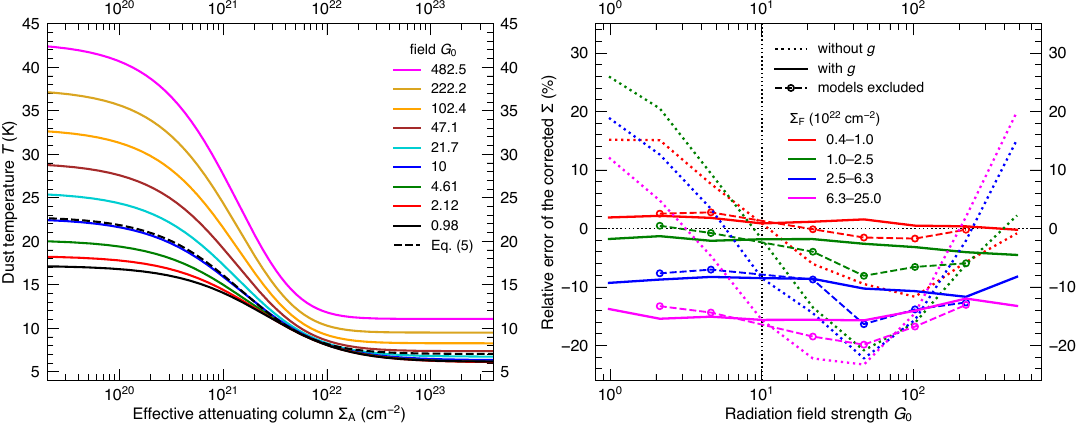}
\caption{Temperature relations and errors of the correction for the grid of radiation fields. \emph{Left}: The relation
$T(\Sigma_{\rm A})$ of Eq.~(\ref{eq:law}) refitted for each field strength $G_0$, compared with the adopted relation for $G_0 = 10$
(dashed line). \emph{Right}: Relative errors of the corrected surface density against $G_0$ in four ranges of the fitted surface
density $\Sigma_{\rm F}$ (medians over the pixels of each range), for $f_{G_0}$ of Eq.~(\ref{eq:factorg0}) without the field factor
($g = 1$, dotted lines) and with $g$ of all $9$ fields (solid lines). Each circle on the dashed lines shows the result of a test
that excluded the models of that $G_0$, with $g$ interpolated in $\log G_0$ between the two neighboring $G_0$; such tests are
impossible for the lowest and highest $G_0$ and for $G_0 = 10$, used for the calibration (vertical dotted line).}
\label{fig:fielderr}
\end{figure*}

The correction method was tested on the grid of radiative transfer models in $9$ radiation fields (Appendix~\ref{sec:grid}), by
comparing for every pixel the factor that the correction applies with the factor required to restore its true surface density.
Without the field factor $g$, the errors of the corrected $\Sigma$ range from $-23$ to $26$\% (Fig.~\ref{fig:fielderr}). They
change sign twice: $\Sigma$ is overestimated in the weakest fields, underestimated for $G_0 \approx 20$--$100$, and again
overestimated at the highest surface densities in the strongest fields.

\subsection{Calculation and tests of the field factor $g$}
\label{app:fieldR}

The field factor $g$ defined in Sect.~\ref{sec:g0corr} was calculated on the models of the grid, which have the same densities for
all $G_0$. Every pixel therefore has the same true $\Sigma$ for all field strengths, but its fitted $\Sigma_{\rm F}$ differs with
the strength, and bins of $\Sigma_{\rm F}$ would compare different pixels at different strengths. The pixels were therefore binned
in their true $\Sigma$, with a width of $0.05$\,dex. The mean $\log\Sigma_{\rm F}$ and the mean logarithm of the required factor
$\Sigma/\Sigma_{\rm F}$ were computed in each bin. The required factor, as a function of $\log\Sigma_{\rm F}$, was interpolated to
the tabulated values of $\log\Sigma_{\rm F}$ and divided by the same function for $G_0 = 10$, which gives the field factor $g$.

With the correction factor $f_{G_0}(\Sigma_{\rm F})$ of Eq.~(\ref{eq:factorg0}) (which includes $g$), the errors of the corrected
$\Sigma$ are within $4$\% of those at $G_0 = 10$ (the errors of the calibration itself) for every $G_0$ and range of $\Sigma_{\rm
F}$ (Fig.~\ref{fig:fielderr}). As an independent test, $g$ was recomputed without the models of one field strength and then
interpolated to that $G_0$. The errors of the corrected $\Sigma$ at that $G_0$ then differ from those at $G_0 = 10$ by up to $8$\%,
instead of $4$\% with the full $g$.

The shape of $g(\Sigma_{\rm F}, G_0)$ follows from the changes of the relation $T(\Sigma_{\rm A})$ of Eq.~(\ref{eq:law}), refitted
on the models of each value of $G_0$ (Fig.~\ref{fig:fielderr}). The constants of the refitted relations, which give $T(\Sigma_{\rm
A})$ at other field strengths, are available at the CDS. The refitted relation for $G_0 = 10$ lies within $0.3$\,K of that of
Eq.~(\ref{eq:law}) up to $\Sigma_{\rm A} = 10^{22}$\,cm$^{-2}$ and within $0.7$\,K at larger $\Sigma_{\rm A}$, although its
constants differ more. Equation~(\ref{eq:law}) was fitted to the larger main grid of core models and to the filaments, so only the
trends of the refitted constants with the field strength are discussed here. The temperature $T_{\rm max}$ rises steadily with
increasing $G_0$, whereas $T_{\rm min}$ stays near $6$--$7$\,K up to $G_0 \approx 20$ and then rises, as the shielded dust is
increasingly heated by the infrared emission of the warmer dust around it. The contrast $T_{\rm max}/T_{\rm min}$ therefore
increases from $2.8$ in the weakest field to about $4$ near $G_0 \approx 50$--$100$ and then decreases slightly. The higher $T_{\rm
max}$ and the steeper decline of $T(\Sigma_{\rm A})$ increase the bias and dominate up to $G_0 \approx 50$. The higher $T_{\rm
min}$ and the overall warming reduce the underestimation of $\Sigma$ in the strongest fields.

\subsection{Estimating the radiation fields of observed clouds}
\label{app:fieldest}

The field strength of a cloud is estimated by comparing the fitted temperatures of its image with those of the grid of models
computed for different $G_0$ (Appendix~\ref{sec:grid}), both derived by \emph{hires} at the same resolution ($13.5$ or
$36.3{\arcsec}$; for other resolutions, the model temperatures are interpolated between the two). For each $G_0$, the median
$T_{\rm F}$ of the model pixels was tabulated in bins of $0.2$\,dex of $\Sigma_{\rm F}$. Since the median $T_{\rm F}$ rises
monotonically with $G_0$, the $T_{\rm F}$ of each pixel of the cloud is converted into $G_0$ by interpolating the tabulated values
of the bin that contains the $\Sigma_{\rm F}$ of the pixel. Only the diffuse bins, between $10^{21}$ and
$6.31{\times}10^{21}$\,cm$^{-2}$, are used. In denser bins, the estimate rises with $\Sigma_{\rm F}$ in every cloud, even in
\object{Scorpius}, which has no strong heating source. The rise does not reflect a stronger field: a dense structure seen through
warm diffuse material has a higher $T_{\rm F}$ than an isolated core of the same $\Sigma_{\rm F}$ (Appendix~\ref{app:twocomp}). The
resulting $G_0$ of a cloud is the median of the estimates in the diffuse bins, weighted by their numbers of pixels
(Table~\ref{tab:g0regions}). The utility \emph{hicorrect} applies this procedure whenever it is given a temperature image and no
field strength.

\begin{table}[ht!]
\caption{Estimates of $G_0$ for $9$ regions observed with \emph{Herschel}, from the \emph{hires} images at $36.3{\arcsec}$.}
\label{tab:g0regions}
\centering
\begin{tabular}{lcccc}
\hline\hline
\noalign{\smallskip}
Cloud & $G_{0,16}$\tablefootmark{\,a} & $G_{0,50}$\tablefootmark{\,a} & $G_{0,84}$\tablefootmark{\,a} & Too warm\tablefootmark{\,b}\\
\noalign{\smallskip}
\hline
\noalign{\smallskip}
\object{Taurus}      &\phantom{0}$<$0.98             &\phantom{0} $<$0.98        &\phantom{0} $<$0.98        & \phantom{0}0.0 \\
\object{California}  &\phantom{0} 4.1                &\phantom{0} 5.7            &\phantom{0} 7.2            & \phantom{0}0.1 \\
\object{Perseus}     &\phantom{0} 3.3                &\phantom{0} 5.2            &\phantom{0} 6.7            & \phantom{0}0.1 \\
\object{Scorpius}    &\phantom{0} 6.9                &\phantom{0} 9.2            & 10\phantom{0}             & \phantom{0}0.0 \\
\object{Orion A}     &\phantom{0} 6.6                & 10\phantom{0}             & 28\phantom{0}             & \phantom{0}2.0 \\
\object{Ophiuchus}   & 15\phantom{0}                 & 31\phantom{0}             & 54\phantom{0}             & \phantom{0}0.7 \\
\object{Aquila}      & 26\phantom{0}                 & 33\phantom{0}             & 40\phantom{0}             & \phantom{0}0.4 \\
\object{W3} \object{W4} \object{W5} & 55\phantom{0}  & 64\phantom{0}             & 75\phantom{0}             & \phantom{0}1.2 \\
\object{Cygnus X}    & 210\phantom{0}\phantom{0}     & 260\phantom{0}\phantom{0} & 330\phantom{0}\phantom{0} & 24.1 \\
\noalign{\smallskip}
\hline
\end{tabular}
\tablefoot{
\tablefoottext{a}{Fields that reproduce the 16th, 50th, and 84th percentiles of $T_{\rm F}$, as medians over the diffuse
bins between $10^{21}$ and $6.31{\times}10^{21}$\,cm$^{-2}$ weighted by their pixels (Appendix~\ref{app:fieldest}); $G_{0,50}$ is
taken as the field of the region. The values preceded by ``$<$'' are upper limits, below the weakest field
of the grid, for which the correction uses $G_0 = 0.98$.}
\tablefoottext{b}{Percentage of the pixels between $10^{21}$ and $1.6{\times}10^{23}$\,cm$^{-2}$ warmer than the models in the
strongest field of the grid. These pixels lie outside the range of the calibration, heated by protostars or nearby massive stars,
and are corrected with the same $f_{G_0}(\Sigma_{\rm F})$ as other pixels.}
}
\end{table}

For the simulated region, computed with $G_0 = 10$, the image of the cloud alone gives $G_0 = 8.8$ ($7.3$ and $10.9$ at the 16th
and 84th percentiles of $T_{\rm F}$), and that of the cloud with its filaments and cores gives $3.2$ ($1.2$ and $4.8$). Most pixels
of its diffuse bins lie in the outer parts of filaments and cores, which are embedded in the cloud, shielded by it from both sides,
and therefore colder than the cloud material along the same lines of sight. They lower the fitted temperatures by $0.1$--$2$\,K.
The field strength of a cloud rich in filaments is therefore underestimated, by a factor of ${\sim}3$ in the simulated region
(Appendix~\ref{sec:field}). The \emph{hires} method estimates $G_0$ from its fit at $36.3{\arcsec}$, using the median $T_{\rm F}$
of the models tabulated at the same resolution. In the simulated region, the diffuse material is about $0.1$\,K colder at this
resolution than at $13.5{\arcsec}$, and the estimate is $2.8$ instead of $3.2$, a difference within the spread of the estimate.

\section{Correction within \emph{hires}}
\label{app:hires}

\subsection{Calibration of the finer-resolution fits}
\label{app:hirescal}

\begin{figure*}[ht!]
\centering
\includegraphics[width=0.9\textwidth]{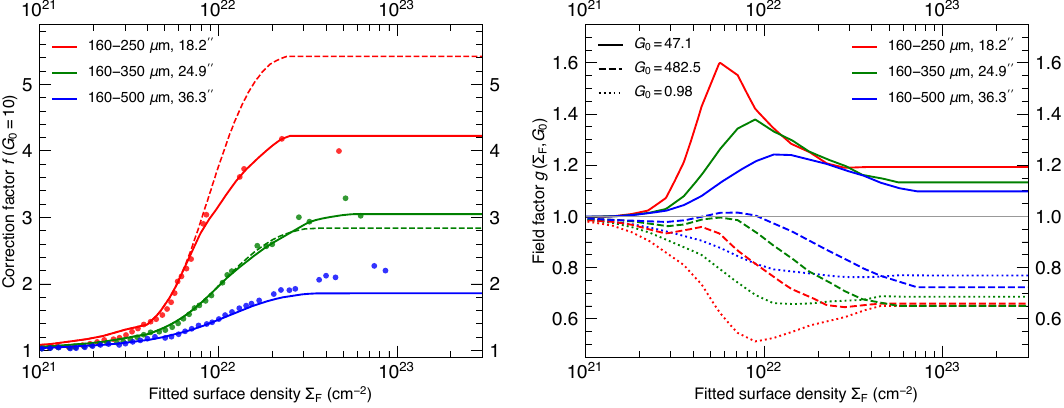}
\caption{Correction factors of the three fits of \emph{hires}, at $160$--$250${\um} ($O = 18.2{\arcsec}$), $160$--$350${\um}
($24.9{\arcsec}$), and $160$--$500${\um} ($36.3{\arcsec}$), against the fitted surface density $\Sigma_{\rm F}$. {\emph{Left}}: The
adopted factors for $G_0 = 10$ (solid), the factors of uniform structures and the diffuse cloud for the two finer-resolution fits
(dashed), and the factors required by the radiative transfer models of the grid (dots; pixels binned in the true surface density,
bins of at least $2000$ pixels). \emph{Right}: The field factors $g$ of the three fits for $G_0 = 47.1$ (solid), $482.5$ (dashed),
and $0.98$ (dotted).}
\label{fig:hiresfits}
\end{figure*}

Above about $5{\times}10^{21}$\,cm$^{-2}$, the factors of the two finer-resolution fits of \emph{hires} (Sect.~\ref{sec:apply})
were calibrated on the radiative transfer models of the grid (Sect.~\ref{sec:modcores}). This is because the surface density of
dense material fitted without the $500${\um} waveband, and even more without the $350${\um} one, depends strongly on the
distribution of temperatures along the line of sight, which uniform structures do not represent well. At $160$--$250${\um}, the
cold interior of a dense uniform structure contributes little to the intensities, so its $\Sigma_{\rm F}$ rises slowly with the
true $\Sigma$ and its factor grows steeply. The models of the grid give higher $\Sigma_{\rm F}$ for the same true $\Sigma$, because
part of their material lies in warmer, less shielded regions. They therefore require smaller factors: the relation of uniform
structures overestimates them by up to $30$\% above $10^{22}$\,cm$^{-2}$ for $160$--$250${\um}, whereas for $160$--$500${\um} it
agrees with the models within a few percent up to $2.5{\times}10^{22}$\,cm$^{-2}$ (Fig.~\ref{fig:hiresfits}).

The factors of the finer-resolution fits therefore change smoothly, between $5{\times}10^{21}$ and $10^{22}$\,cm$^{-2}$, from those
of the uniform structures to those that the models of the grid require at $G_0 = 10$. The required factors were obtained as for the
field factor (Appendix~\ref{app:fieldR}), at the resolution of each fit. The factors are held at their maximum, reached at
$2.5{\times}10^{22}$\,cm$^{-2}$ for $160$--$250${\um} and at $5.7{\times}10^{22}$\,cm$^{-2}$ for $160$--$350${\um}.

The field factors $g$ of the finer-resolution fits were determined in the same way as that of the default set
(Appendix~\ref{app:fieldR}), from the images of the grid of each field at the resolutions of those fits ($18.2$ and
$24.9{\arcsec}$), with the true surface density convolved to the same resolution and the temperatures that \emph{hires} fits there.
They depend much more strongly on the field: at $G_0 = 47$, the factor of the fit at $160$--$250${\um} is up to $1.6$ times that at
$G_0 = 10$ (Fig.~\ref{fig:hiresfits}), and that of the default set of wavebands up to $1.24$ times (Fig.~\ref{fig:fieldfactor}).
Applied to the fit at $160$--$500${\um} at $36.3{\arcsec}$, the same derivation reproduces the field factor of the default set
within $1$\% over most of its range and within $3$\% everywhere.

With their own field factors and the factors calibrated on the models, the median errors of the corrected surface densities of the
grid pixels in all fields are within ${-}3$ to $7$\% for $160$--$350${\um} and ${-}11$ to $17$\% for $160$--$250${\um}, where the
largest error comes from holding the factor at its maximum above $2.5{\times}10^{22}$\,cm$^{-2}$. Without this calibration, with
the factors of the uniform structures and the diffuse cloud and the field factor of the default set, they were up to $52$\% and
$128$\%.

\subsection{Noise suppression in the finer-resolution fits}
\label{app:hiresnoise}

The correction factors of the two finer-resolution fits are up to about $2.5$ times those of the coarsest fit
(Fig.~\ref{fig:hiresfits}), and they vary from pixel to pixel with the noise of the fitted temperatures, which they would amplify
in the differential terms derived from the images of Eq.~(\ref{eq:hirescorr}). Three steps prevent this.

(1) The temperatures $\Tim_{\!n}$ of Eq.~(\ref{eq:hirescorr}) are filtered over $O_{n}$, with consecutive median and mean filters,
and their differences from the fitted ones, averaged within a radius of $0.75\,O_{n}$, are restored where they are significant,
with the weights of step (2) below. This removes the noise of single pixels but keeps real temperature structures, such as cold
centers of barely resolved cores.

(2) Each differential term $\Delta$ derived with the temperatures $\Tim_{\!n}$ of a finer-resolution fit ($n = 1, 2$) is replaced
by $\Delta_{3} + w\,(\Delta - \Delta_{3})$, where $\Delta_{3}$ is the term $\Delta$ derived from the images corrected with the
factors $\mathcal{F}_{3}$ of the coarsest fit ($O_{3} = 36.3{\arcsec}$), before \emph{hires} sums the terms. The weight $w$
increases linearly from $0$ to $1$ as $|\langle\Delta_{\rm U}\rangle|$ increases from $3\sigma_{\rm U}$ to $6\sigma_{\rm U}$, where
$\Delta_{\rm U}$ is the term $\Delta$ derived from the uncorrected images and $\langle\Delta_{\rm U}\rangle$ is its average within
a radius of $0.75\,O_\lambda$, which suppresses the noise of single pixels ($O_\lambda$ is the resolution of the waveband of the
term). The noise $\sigma_{\rm U}$ is the standard deviation of the pixel-scale residual $\Delta_{\rm U} - \langle\Delta_{\rm
U}\rangle$, estimated as $1.4826$ (exact for Gaussian noise) times its median absolute deviation over the half of the observed area
with the lower surface densities. Unlike $\Delta_{\rm U}$, the residual contains little of the faint structures of the cloud, so
the results hardly depend on the extent of the image. Significant structures thus keep the factors of their own fits, whereas
pixels dominated by noise get the smoother factors of the coarsest fit.

(3) The ratio of the corrected to the uncorrected image is limited to at least $1$, as all factors exceed $1$, so that the
correction cannot deepen artificial depressions near bright peaks, and it is filtered with a median over $3{\times}3$ pixels to
remove the remaining spikes of one or two pixels. Next to very bright peaks, noisy images may give negative terms, with or without
the correction, so each term is limited from below to ${-}0.75$ times the surface density accumulated from the coarser resolutions,
which leaves other pixels practically unchanged.

\section{Inadequacy of the observed colors and fitted temperatures for the correction}
\label{app:onlysigma}

\subsection{Insufficient accuracy of the observed colors}
\label{app:colors}

\begin{figure*}[ht!]
\centering
\includegraphics[width=0.9\textwidth]{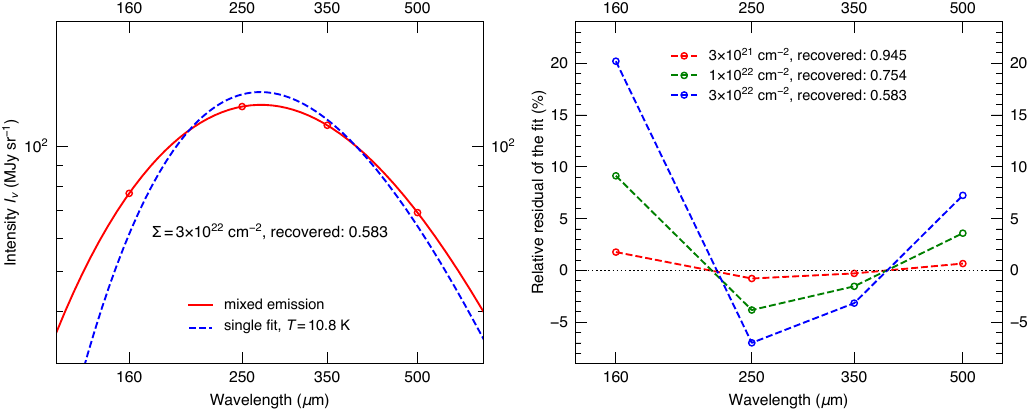}
\caption{Single-temperature fits to lines of sight with a mixture of temperatures. \emph{Left}: The emission of a line of sight
through a uniform layer of $3{\times}10^{22}$\,cm$^{-2}$, summed over depth, and the single modified blackbody fitted to it in the
four wavebands. \emph{Right}: The relative residuals of that fit, for layers of three total surface densities, with the fraction of
the true $\Sigma$ recovered. The residuals grow with the surface density but hardly exceed the calibration uncertainties of
$20${\%} at $160${\um} and $10${\%} at the longer wavebands.}
\label{fig:mixing}
\end{figure*}

The temperature structure along a line of sight could, in principle, be measured by fitting more than one component to the observed
spectrum. Without noise, a two-temperature fit (with two surface densities) at $160$--$500${\um} recovers $0.98$ of the true
surface density at the centers of the cores of the grid, against $0.66$ for the single-temperature fit (medians). However, the
residuals of the latter are only ${\sim}5$\% (rms), with the same pattern as for the uniform layers in Fig.~\ref{fig:mixing},
mostly below the calibration uncertainties. The underestimation of $\Sigma$ is ${\sim}7$ times the rms residual, so any method that
infers it from the colors amplifies the photometric errors by that factor. The correction must therefore be calibrated on models in
which the answer is known.

\subsection{Ambiguity of the fitted temperatures}
\label{app:tcorr}

Corrections that, besides $\Sigma_{\rm F}$, depend on the fitted temperature $T_{\rm F}$ were tested on the radiative transfer
models and on the simulated star-forming region, but each of them failed in some cases. The reason is that the correction is
required by the material along the line of sight of each pixel, which may include fluctuations of the diffuse cloud and several
overlapping structures, and $T_{\rm F}$ does not reveal how that material is distributed. The underestimation of $\Sigma$ depends
on how much of the material is shielded from the external radiation, hence on the surface densities, shapes, and concentrations of
the density enhancements and on the radiation field. A deviation of $T_{\rm F}$ of either sign can be caused by a different field,
by a superposition of a structure and a cloud, or by the central concentration of a structure, which require different, even
opposite, changes of the correction factor (Fig.~\ref{fig:fieldfactor}, Appendices~\ref{app:concentr} and \ref{app:twocomp}). The
models computed for different field strengths vary $G_0$ and the concentrations of the cores, the simulated star-forming region
adds a fluctuating cloud and overlapping structures, and the fitted temperature of a single pixel cannot distinguish these causes.

\section{Uncertainties and limitations}
\label{sec:limits}

\begin{table}[ht!]
\caption{Accuracy of surface densities and masses derived from \emph{Herschel} images at $160$--$500${\um}.}
\label{tab:accuracy}
\centering
\setlength{\tabcolsep}{2pt}
\begin{tabular}{lll}
\hline\hline
\noalign{\smallskip}
Quantity\tablefootmark{\,a,d} & Uncorrected\tablefootmark{b} & Corrected\tablefootmark{c} \\
\noalign{\smallskip}
\hline
\noalign{\smallskip}
\multicolumn{3}{l}{\emph{Method, accuracy ratios}} \\
total $\Sigma$ in cores      & 0.78 (0.56--0.93) & 0.99 (0.91--1.02) \\
core mass $M$                & 0.61 (0.44--0.85) & 0.96 (0.70--1.10) \\
filament crest $\Sigma$      & 0.42--0.86        & 0.78--0.94        \\
filament $\Lambda$           & 0.60--0.96        & 0.93--1.01        \\
filament width $H_{13.5}$    & 1.21--1.65        & 1.15--1.31        \\
diffuse cloud $\Sigma$       & 0.76              & 0.89 (0.86--0.94) \\
\noalign{\smallskip}
\hline
\noalign{\smallskip}
\multicolumn{3}{l}{\emph{Method, relative errors}} \\
core center $\Sigma$         & $-0.45$           & $-0.14$           \\
filament slope $\alpha_{13.5}$\tablefootmark{e} & ${\ge}{-0.22}$ & ${\pm}0.05$ \\
filament flanks in a cloud   & \quad\,\,\,--                & $-0.13$ to $0.06$ \\
superposed structures        & \quad\,\,\,--                & $-0.13$ to $0.21$ \\
field $G_0 = 0.98$--$483$    & \quad\,\,\,--                & $-0.16$ to $0.02$ \\
inclined layers (mean)       & \quad\,\,\,--                & $0$--$0.26$       \\
inclined filaments (mean)    & \quad\,\,\,--                & $0$--$0.09$       \\
\noalign{\smallskip}
\hline
\noalign{\smallskip}
\multicolumn{3}{l}{\emph{Parameters and data, relative errors}} \\
$G_0$ wrong by a factor of $2.2$  & \quad\,\,\,--           & $-0.12$ to $0.12$ \\
$T_{\rm min}$ wrong by $\pm 1$\,K & \quad\,\,\,--           & $-0.21$ to $0.49$ \\
calibration $10$\% at $500${\um} & 0.16--0.18    & 0.16--0.23        \\
\noalign{\smallskip}
\hline
\end{tabular}
\tablefoot{
\tablefoottext{a}{Accuracy ratios are derived values divided by true ones. Values are medians over the models, with the 16th and
84th percentiles in parentheses where available; ranges span the models. The cores are the $1815$ models of the subdivision grid
($1750$ for $M$), with the central values taken as medians within $6{\arcsec}$ of the center; the filaments are the $7$ isolated
cylinders ($6$ for $H_{13.5}$, whose true value is $48{\arcsec}$). For the diffuse cloud, the range is that between $10^{21}$ and
$10^{22}$\,cm$^{-2}$.}
\tablefoottext{b}{The $\Dim_{13.5}$ derived with \emph{hires}, or a single modified blackbody fit.}
\tablefoottext{c}{The same as (\emph{b}) after the correction of Eq.~(\ref{eq:correction}).}
\tablefoottext{d}{Determined in Sects.~\ref{sec:valgrid} (cores), \ref{sec:cyl} (filaments), and \ref{sec:sim} (diffuse cloud,
filament flanks), and in Appendices~\ref{app:twocomp} (superposed structures), \ref{app:fieldR} (field), and \ref{sec:limits} (other rows).}
\tablefoottext{e}{Absolute error of the slope.}
}
\end{table}

\subsection{Summary of the accuracy}
\label{sec:accuracy}

Table~\ref{tab:accuracy} collects the accuracies determined on noiseless models, before and after the correction.
With the dust properties and the radiation field known exactly, the errors of the method, ${\sim}20$\% in diffuse material and
${\sim}25$\% in dense structures, are the quadrature sums of the underestimation remaining after the correction and the errors
caused by superposed structures. A local $G_0$ that differs by a factor of ${\sim}2$ from the value adopted for the entire cloud,
the calibration uncertainties of \emph{Herschel}, and an error of $1$\,K in $T_{\rm min}$ raise them to realistic errors of
${\sim}30$\% and ${\sim}50$\%, with the error in $T_{\rm min}$ as the largest term in dense structures. The errors of $\Sigma$
correspond to ${\sim}2$\,K in the corrected temperature (Eq.~(\ref{eq:sensitivity})). Uncorrected images underestimate $\Sigma$ by
$10$--$25$\% in diffuse material and by factors of $1.2$--$2.4$ in dense structures, with $T$ overestimated by $1$--$4$\,K. These
estimates are for $G_0 = 0.98$--$483$ and for lines of sight without internal heating. In addition, the absolute dust opacity is
uncertain by a factor of $1.5$--$2$ \citep{Roy+2014} and may increase in dense cores \citep{Ossenkopf+Henning1994, Juvela+2015},
and a spectral index of $1.67$ or $2.4$ instead of $2$ changes the derived core masses by a factor of ${\sim}2$
\citep{Menshchikov2016}.

\subsection{Errors of estimated footprints and core masses}
\label{app:footprint}

\begin{figure}
\centering
\includegraphics[width=0.9\columnwidth]{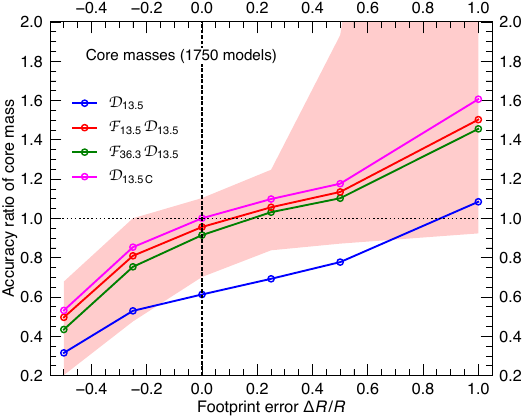}
\caption{Accuracy ratio of the core mass $M$ as a function of the relative error $\Delta R/R$ of the estimated footprint radius,
for the $1750$ models of the subdivision grid (only $1532$ and $1154$ of them at $\Delta R/R = 0.5$ and $1$). The background is
taken in a ring just outside the footprint. The lines are medians for the uncorrected images $\Dim_{13.5}$ of \emph{hires}, the
same images corrected with $\mathcal{F}_{13.5}$ or $\mathcal{F}_{36.3}$, and the images $\Dim_{13.5{\rm C}}$ corrected within
\emph{hires} (Sect.~\ref{sec:apply}); the band marks the 16th to 84th percentiles for $\mathcal{F}_{13.5\,}\Dim_{13.5}$.}
\label{fig:footprint}
\end{figure}

In observed images, the footprints of cores estimated by source extraction can be inaccurate. A footprint radius $R$ underestimated
by $\Delta R/R = 0.25$ or $0.5$ lowers the median accuracy ratio of the corrected mass from $0.96$ to $0.81$ or $0.50$, because
part of the core is counted as background. A radius overestimated by $0.25$ or $0.5$ raises the ratio to $1.06$ or $1.13$, because
the background is then taken farther out in the declining envelope (Fig.~\ref{fig:footprint}). In real images, the errors can be
larger, because fluctuating backgrounds change the measured sizes and masses of faint cores
\citep[Appendix~A]{Menshchikov2021bench}. In addition, the background of an embedded core is rim-brightened, so its value just
outside the core is too high, and its subtraction underestimates the masses of resolved cores typically by factors of up to
${\sim}2$ \citep[Appendix~B]{Menshchikov2016}.

\subsection{Other sources of uncertainty}
\label{app:othererr}
\label{sec:field}

In \object{Aquila}, the field factor varies by only $\pm 3$\% between the values of $G_0$ at the 16th and 84th percentiles of the
temperature of the diffuse material (Appendix~\ref{app:fieldest}). A local $G_0$ higher or lower by a factor of $2.2$ or $4.7$ than
the value adopted for the entire cloud gives errors of the corrected $\Sigma$ from $-12$ to $12$\% or from $-19$ to $22$\%
(Fig.~\ref{fig:fielderr}). The underestimation of $G_0$ by a factor of ${\sim}3$ in a cloud rich in filaments
(Appendix~\ref{app:fieldest}) gives errors between these two ranges.

\label{sec:incl}

A plane-parallel layer or a cylindrical filament seen at an angle $i$ from its normal or from the perpendicular to its axis has the
same temperature profile along the line of sight, but $\Sigma$ and $\Sigma_{\rm F}$ larger by $(\cos i)^{-1}$. The required
correction factor does not change, whereas the correction applies the factor of a denser structure and overestimates $\Sigma$ by up
to $37$\% at $i = 70\degr$. Averaged over random orientations, the error is up to $26$\% for layers and $9$\% for filaments, with
all maxima at $\Sigma_{\rm F} \approx (5$--$7){\times}10^{21}$\,cm$^{-2}$ (Fig.~\ref{fig:relation}).

\label{sec:floor}

The correction factor is very sensitive to $T_{\rm min} = 7.0$\,K in Eq.~(\ref{eq:law}). Lowering it by $1$\,K raises the factor by
$30$\% at $10^{22}$\,cm$^{-2}$ and by $49$\% at $3{\times}10^{22}$\,cm$^{-2}$, and raising it by $1$\,K lowers the factor by $13$
and $21$\%. The fit constrains $T_{\rm min}$ well (Fig.~\ref{fig:shielding}), other models of prestellar cores give central
temperatures of $7$--$8$\,K \citep{Evans+2001, Zucconi+2001}, and the adopted error of $1$\,K is comparable to their differences
and to the changes of $T_{\rm min}$ with the field strength (Appendix~\ref{app:fieldR}).

\label{sec:calerr}

The correction fits nothing and multiplies each pixel by a slowly varying factor, so it is insensitive to noise: realistic Gaussian
noise changed the total corrected surface density by less than $0.5$\%. A calibration error of $10$\% at $500${\um} changes the
uncorrected $\Sigma$ by $16$--$18$\% and the corrected one by $16$--$23$\%, the correction enlarging the error by up to $1.4$ times
only where $f$ rises most steeply, around $\Sigma_{\rm F} \approx 10^{22}$\,cm$^{-2}$.

\label{sec:notdo}

The calibration assumes only external heating. Lines of sight through protostars, around which the temperature increases inward,
are corrected as well, to keep the correction independent of source extraction, so the masses of protostellar cores measured in
corrected images should be used with caution.

\end{document}